\documentclass[extra,mreferee]{gji} 

\usepackage[T1]{fontenc}
\usepackage{timet,color}
\usepackage[fleqn]{amsmath}
\usepackage{amssymb}
\usepackage{graphicx} 
\usepackage{booktabs}
\usepackage{multirow}          
\usepackage{subcaption}        

\usepackage{url}
\usepackage[mathlines]{lineno}

\usepackage[colorlinks=true,urlcolor=blue,citecolor=blue,linkcolor=blue]{hyperref}

\title[Transfer-learned FNO at Kashiwazaki--Kariwa]
      {Site-specific seismic ground-motion prediction at Kashiwazaki--Kariwa using transfer-learned Fourier neural operators}
 
\author[M. Bakhkhakh et al.]{
Mouad Bakhkhakh,$^{1,2}$
Filippo Gatti,$^{2}$
Michail Korres,$^{1}$
Vinicius Alves Fernandes,$^{1,3}$
\and
Irmela Zentner,$^{1,3}$
Fernando Lopez-Caballero,$^{2}$ and Didier Clouteau,$^{2}$\\
$^{1}$\'Electricit\'e de France (EDF), R\&D Department, Palaiseau, France. E-mail: mouad.bakhkhakh@edf.fr\\
$^{2}$Laboratoire de M\'ecanique Paris-Saclay (LMPS), Universit\'e Paris-Saclay, Gif-sur-Yvette, France\\
$^{3}$IMSIA (UMR 9219), CNRS, EDF, ENSTA, Institut Polytechnique de Paris, Palaiseau, France}

\date{}

\begin{document}

\maketitle

\begin{summary}
Accurate prediction of earthquake ground motion in complex geology is required for the seismic safety assessment of nuclear facilities. Three-dimensional physics-based simulations provide high-fidelity outputs, but their cost limits the ensembles needed for uncertainty quantification. This work uses a multiple-input Fourier neural operator as a surrogate for three-component free-surface velocity at the Kashiwazaki--Kariwa Nuclear Power Plant, Japan. The operator is pretrained on a database of horizontally layered media and fine-tuned on a database of 1000 spectral-element simulations of the folded geology of the site, in which the geological model, layer velocities, interface shape, and source parameters vary. On the held-out test set, fine-tuning on 800 simulations raises the phase goodness-of-fit score from good to excellent, from $6.24$ to $8.93$ out of 10, and the envelope score from $6.19$ to $7.68$. Training the same network from scratch on these 800 simulations remains below these scores. Chained fine-tuning reduces the number of new folded simulations. Its first stage uses 800 simulations of one reference geology that have already been generated, and about 100 new simulations of the full folded database then reach the envelope level obtained by direct fine-tuning with 800 simulations. The two protocols meet once that folded set is large. Within the band resolved by the mesh, the surrogate supplies ensembles for site-response studies at a small fraction of the simulation cost.
\end{summary}
 
\begin{keywords}
Earthquake ground motions -- Site effects -- Computational seismology -- Wave propagation -- Machine learning -- Earthquake hazards

\end{keywords}
\section{Introduction}
\label{sec:intro}

Accurate seismic design of nuclear facilities requires a precise understanding of how local soil and site conditions influence earthquake ground motion. The Kashiwazaki–Kariwa Nuclear Power Plant (KKNPP) in Japan is located in complex geological conditions, including folded subsurface structures and strong shear-wave velocity contrasts that generate significant spatial variability in ground motion \citep{gatti2018gji,gatti2018sdee}. Such variability is a consequence of complex near-surface geology: sedimentary basins and topographic irregularities produce basin resonance, edge effects, and laterally varying amplification that one-dimensional site-response analyses cannot capture \citep{bard1985two,kawase1996cause,chaljub2015}, while small-scale heterogeneities further increase waveform incoherence across short distances \citep{imperatori2013broad}.

During the 2007 Niigata Chuetsu-Oki earthquake ($M_\mathrm{w}\,6.6$), this variability was clearly observed in the plant recordings. Those recordings formed the basis of the KARISMA
(KAshiwazaki--Kariwa Research Initiative for Seismic Margin Assessment)
international benchmark exercise organised in 2009 by the IAEA and OECD/NEA
\citep{iaea2013}. They are the reference data of the physics-based studies at the site \citep{gatti2018gji, gatti2018sdee, korres2023jee}.

\citet{gatti2018sdee} developed a broadband 3D source-to-site simulation framework at KKNPP using SEM3D \citep{sem3d}, a high-fidelity spectral-element solver for wave propagation in complex and heterogeneous media, and assessed it against the KARISMA recordings. Their results showed that surface ground motion is strongly controlled by the folded regional geology and associated velocity contrasts. \citet{gatti2018gji} further analysed how three-dimensional regional geology modifies incident wavefields at KKNPP by contrasting laterally homogeneous layered models with a three-dimensional representation of the local folded geology beneath the facility. Their regional-scale simulations of the 2007 aftershocks demonstrated that the folded sedimentary structure produces strongly heterogeneous surface amplification and improves agreement with the plant recordings relative to one-dimensional stratified approximations. This underscores the need to retain three-dimensional path effects in source-to-site analyses, as also emphasized by \citet{chaljub2015} regarding the critical role of surface waves and interface representation in sedimentary basins.

Building on this regional framework, \citet{korres2021,korres2023jee} proposed a physics-based methodology to improve seismic response prediction of critical structures using 3D regional-scale earthquake simulations. The approach combines the Spectral Element Method (SEM) for large-scale source-to-site wave propagation with the Finite Element Method (FEM) for detailed local soil--structure interaction (SSI) analysis, using the KARISMA recordings at KKNPP \citep{iaea2013,gatti2018sdee}. The proposed methodology showed excellent accuracy, with quantitative validation based on goodness-of-fit criteria yielding high performance scores \citep{korres2021,kristekova2009gof}. However, the full 3D physics-based simulation chain remains computationally expensive. In parallel, probabilistic seismic hazard and risk studies for nuclear facilities require ensembles of ground-motion scenarios that explicitly propagate uncertainties through the hazard-to-structure chain \citep{bergethierry2020}. Within the recent METIS framework \citep{Korres2024METIS}, site-response and soil--structure analyses can be performed consistently with rock-reference hazard while still exploring variability in soil properties and incident wavefields \citep{alvesfernandes2024wcee}. However, at this spatial scale, repeated three-dimensional wave-propagation calculations quickly become the limiting step.

To address the computational bottleneck, surrogate models offer an efficient alternative by learning the  relationship between the input and output from a limited set of high-fidelity simulations. Classical approaches, including Gaussian Processes (GP) \citep{williams2006gp,henderson2023gp}, Polynomial Chaos Expansion (PCE) \citep{sudret2008pce,sochala2020rom}, and reduced-order models (ROM) \citep{rekoske2023rom}, either predict scalar ground-motion indicators \citep{cruzjimenez2018pce}, require fixed geological configurations \citep{tamhidi2021gp}, or do not generalize beyond the training domain \citep{rekoske2023rom}. Scientific machine learning (SciML) methods, and neural operators in particular, learn mappings between function spaces and can predict full spatio-temporal wavefields for varying 3D geology and source parameters \citep{li2020fno}. \citet{lehmann2025mifno} introduced the MIFNO, pretrained on the HEMEW$^S$-3D database \citep{lehmann2024essd}. \citet{lehmann2023neurips} further showed that transfer learning on a small site-specific dataset can substantially improve predictions for nuclear-relevant geology in southeastern France at the site of the 2019 Le Teil earthquake \citep{ritz2020}.

In this study, we apply MIFNO to predict seismic ground motion at the KKNPP site. The pretrained model was trained on horizontally layered media, so it has to be fine-tuned on site-specific simulations. A first fine-tuning, on a simpler SEM3D \citep{sem3d} database with one reference geology and fixed interfaces, has already been reported \citep{bakhkhakh:hal-05713609}. In the present work, the database is more complex: it keeps the folded layering and the velocity contrasts of \citet{gatti2018sdee}, varies among three geological models and adds the interface deformations and the intra-layer heterogeneities. We quantify performance using envelope and phase GOF criteria \citep{kristekova2009gof} and compare direct fine-tuning, training from scratch, and chained fine-tuning. The chained route keeps the simpler database as its first stage, then adapts the operator on the full folded database.

The remainder of the paper is organized as follows. Section~\ref{sec:physics} describes the reference physics-based framework at KKNPP. Section~\ref{sec:surrogate} presents the surrogate modeling framework and MIFNO architecture. Section~\ref{sec:training} details the MIFNO training and transfer-learning protocol. Section~\ref{sec:results} reports the validation: a comparison of peak ground acceleration (PGA) with a
ground-motion prediction equation (GMPE), then the waveform and goodness-of-fit analysis,
including chained fine-tuning, and closes with the implications for nuclear seismic hazard
analysis.
Section~\ref{sec:conclusion} presents the conclusions and future perspectives.

\section{Reference physics-based framework at KKNPP}
\label{sec:physics}

In this study, ground motion at KKNPP is computed using SEM3D \citep{sem3d}. These simulations are adopted as the reference solution. The analysis focuses on regional-scale source-to-site wave propagation through the folded geological structure beneath Kashiwazaki--Kariwa. This framework has been validated previously against plant-area recordings, notably for the 2007 Niigata Chuetsu-Oki earthquake and related aftershock sequences \citep{gatti2018sdee,korres2023jee}, following the geological and numerical setup of \citet{gatti2018sdee}. The performance of the fine-tuned MIFNO surrogate is therefore assessed by its ability to accurately reproduce the three-component free-surface velocity wavefields from these reference SEM3D simulations.

\subsection{Geological model}
\label{sec:geology}

The regional subsurface beneath Kashiwazaki--Kariwa consists of a folded sedimentary sequence overlying a seismological basement. Following previous site-specific studies \citep{gatti2018sdee,gatti2018gji,korres2021}, the main units are the Nishiyama, Shiiya, Upper and Lower Teradomari, Nanatani and Green Tuff formations, their corresponding mechanical properties are provided by \citet{gatti2018sdee} and listed in Table \ref{tab:properties_kknpp}.

\begin{table}
  \centering
  \caption{Reference mechanical properties of the KKNPP layers \citep{gatti2018sdee}.}
  \label{tab:properties_kknpp}
  \begin{tabular}{llll}
    \toprule
    Layer & $V_\mathrm{S}$ [$\mathrm{m\,s^{-1}}$] & $V_\mathrm{P}$ [$\mathrm{m\,s^{-1}}$] & $\rho$ [$\mathrm{kg\,m^{-3}}$]\\
    \midrule
    Nishiyama & $700$ & $1900$ & $1700$ \\
    Shiiya & $1200$ & $2200$ & $2100$ \\
    Upper Teradomari & $1700$ & $3300$ & $2300$ \\
    Lower Teradomari & $2000$ & $4200$ & $2400$ \\
    Nanatani & $2000$ & $4600$ & $2500$ \\
    Green Tuff & $2600$ & $5200$ & $2600$ \\
    Seismic bedrock & $2600 \longrightarrow 2750$ & $5200$ & $2600$ \\
    \bottomrule
  \end{tabular}
\end{table}

\begin{figure}
  \centering
  \begin{subfigure}[t]{0.49\textwidth}
    \centering
     \includegraphics[width=\textwidth]{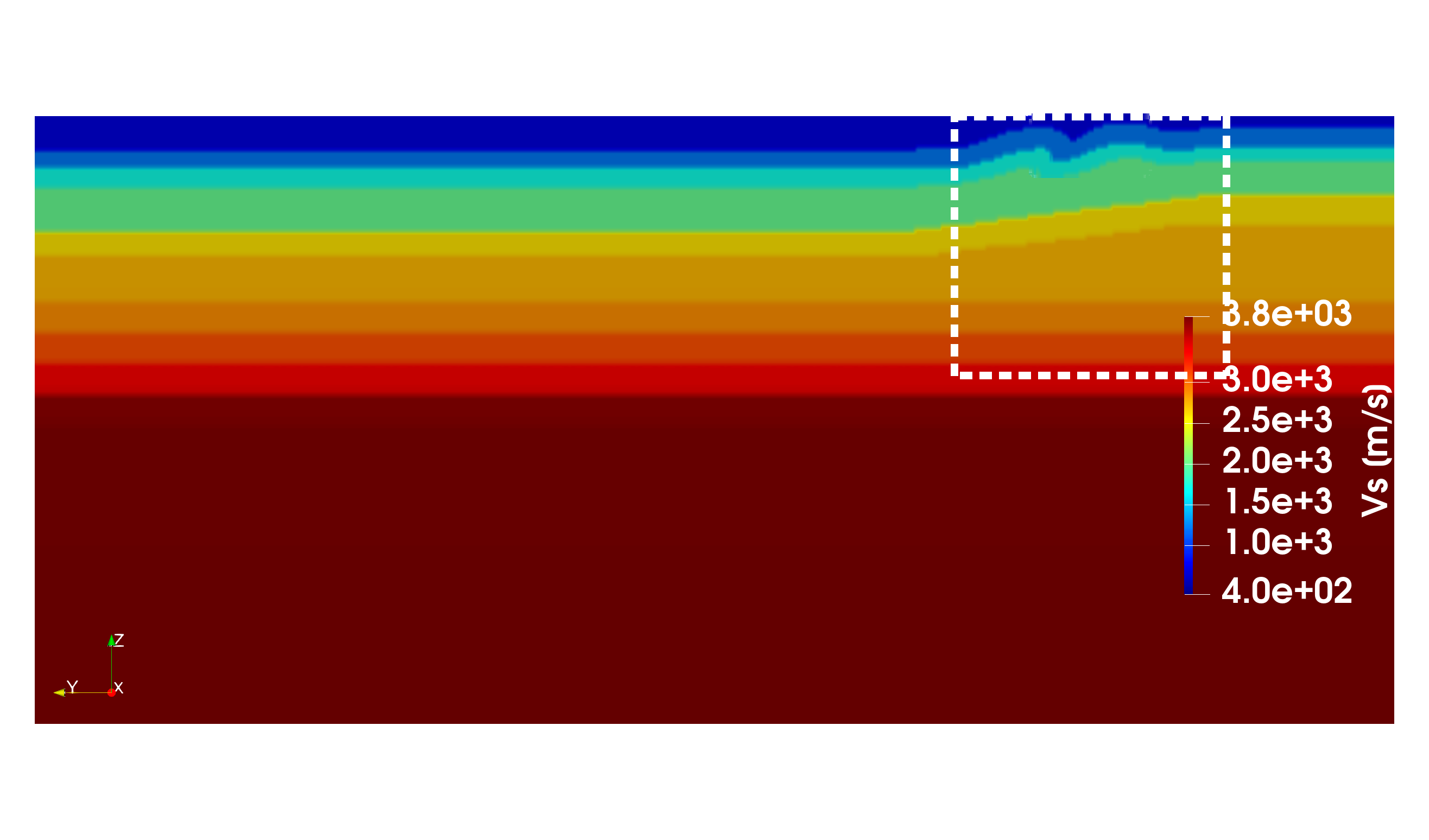}
    \caption{Z model, north--south section.}
    \label{fig:Z_AA_SEM}
  \end{subfigure}
  \hfill
  \begin{subfigure}[t]{0.49\textwidth}
    \centering
    \includegraphics[width=\textwidth]{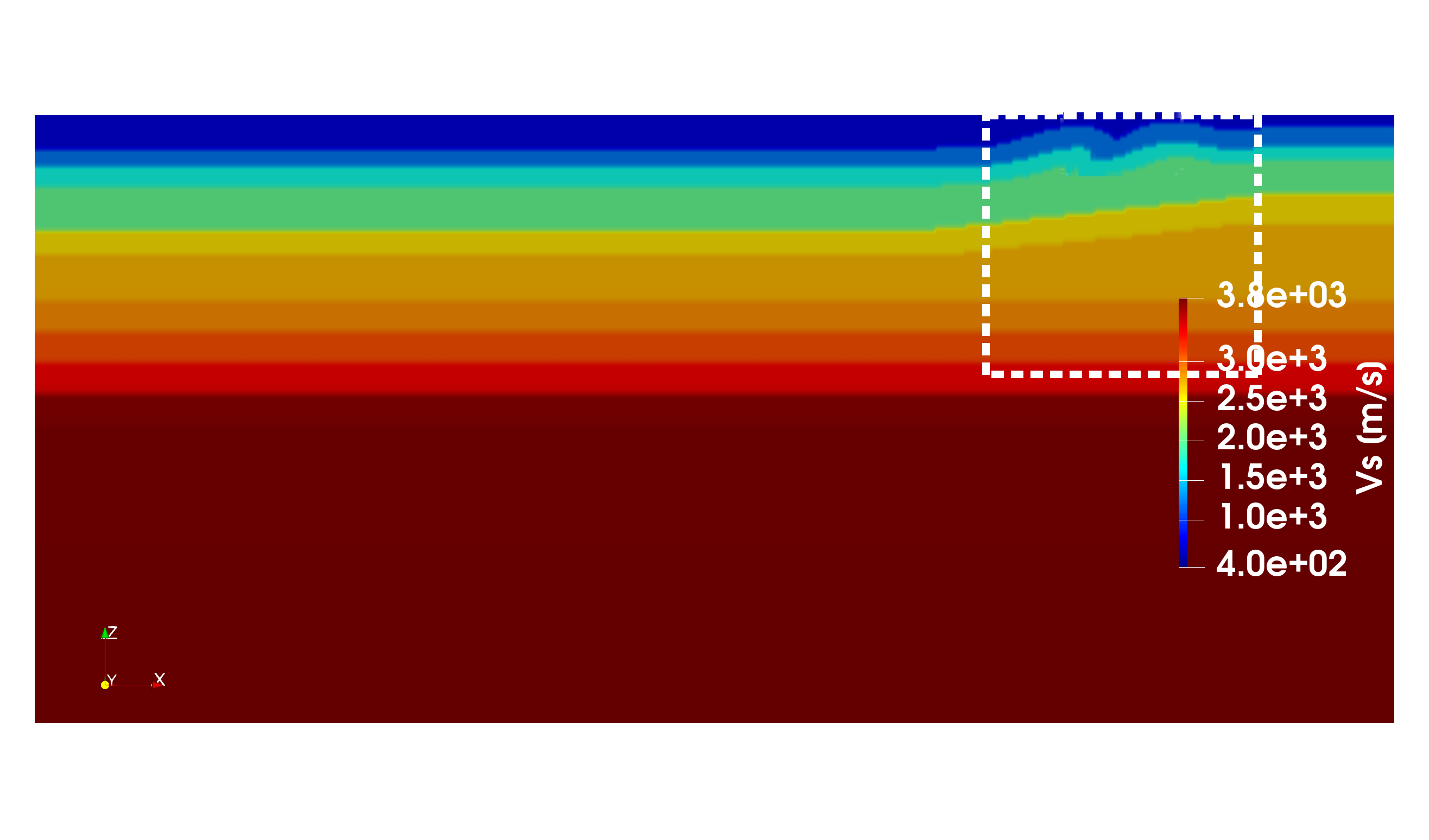}
    \caption{Z model, east--west section.}
    \label{fig:Z_BB_SEM}
  \end{subfigure}
  \begin{subfigure}[t]{0.49\textwidth}
    \centering
     \includegraphics[width=\textwidth]{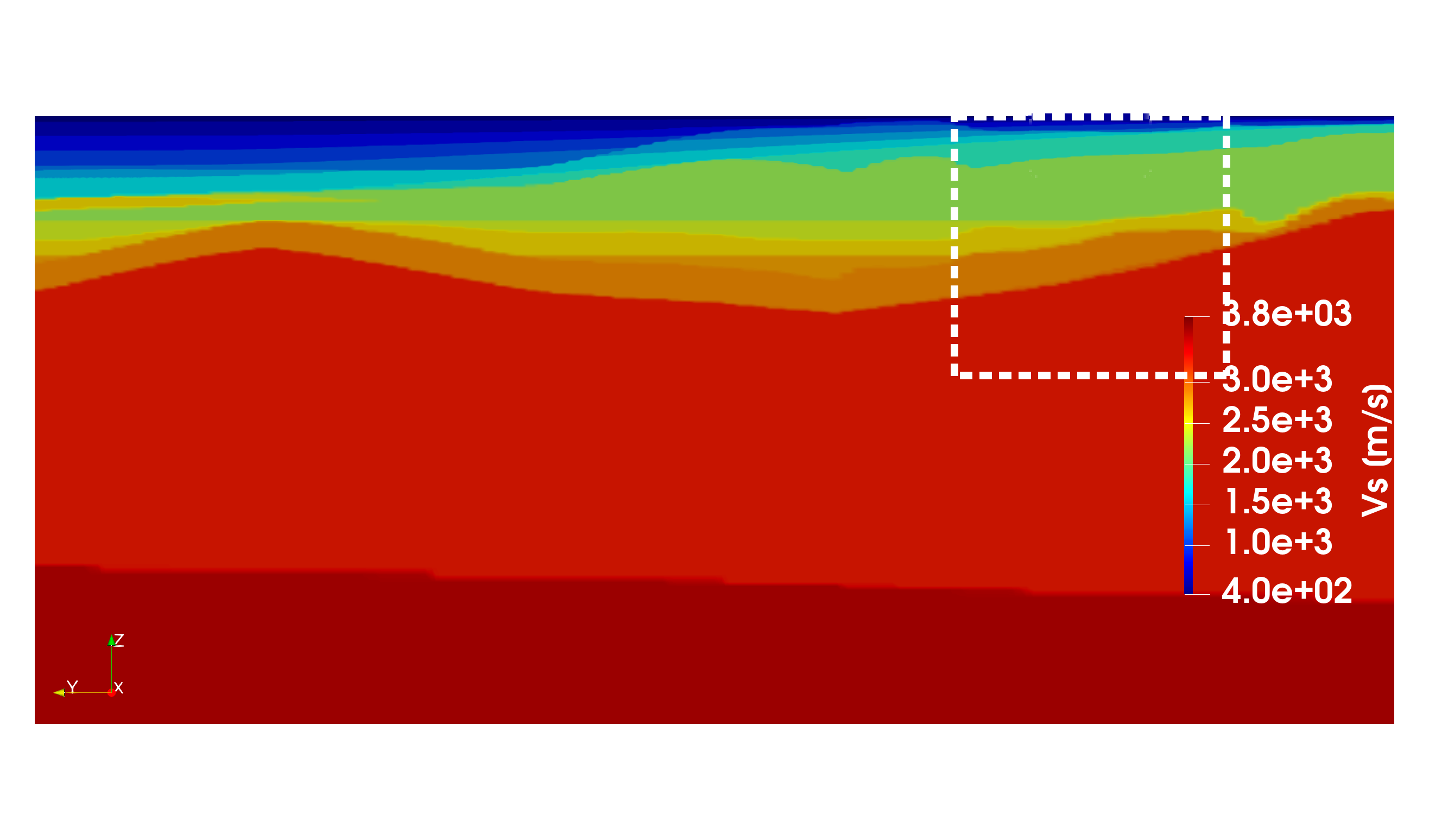}
    \caption{R model, north--south section.}
    \label{fig:R_AA_SEM}
  \end{subfigure}
  \hfill
  \begin{subfigure}[t]{0.49\textwidth}
    \centering
    \includegraphics[width=\textwidth]{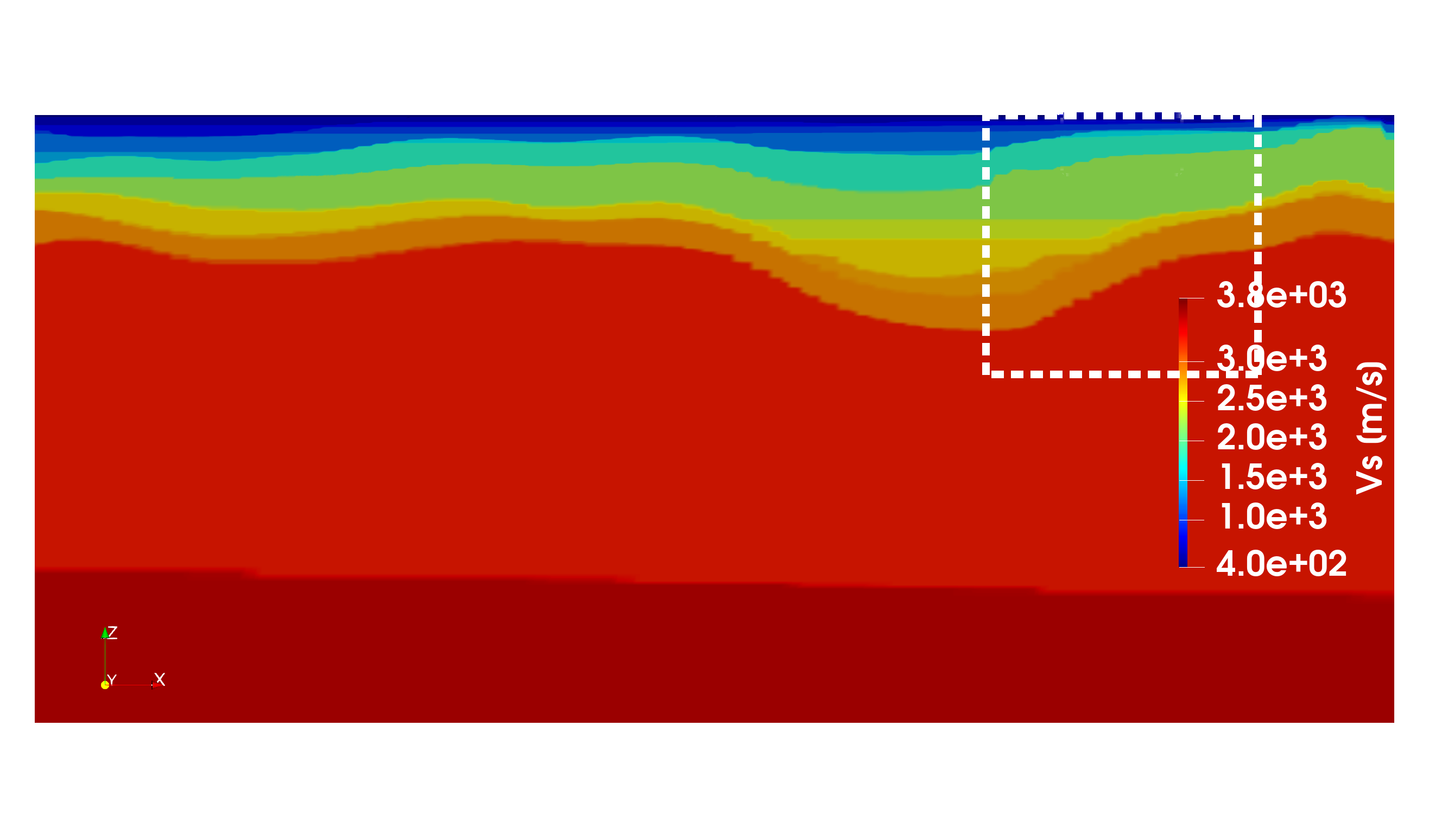}
    \caption{R model, east--west section.}
    \label{fig:R_BB_SEM}
  \end{subfigure}
  \begin{subfigure}[t]{0.49\textwidth}
    \centering
     \includegraphics[width=\textwidth]{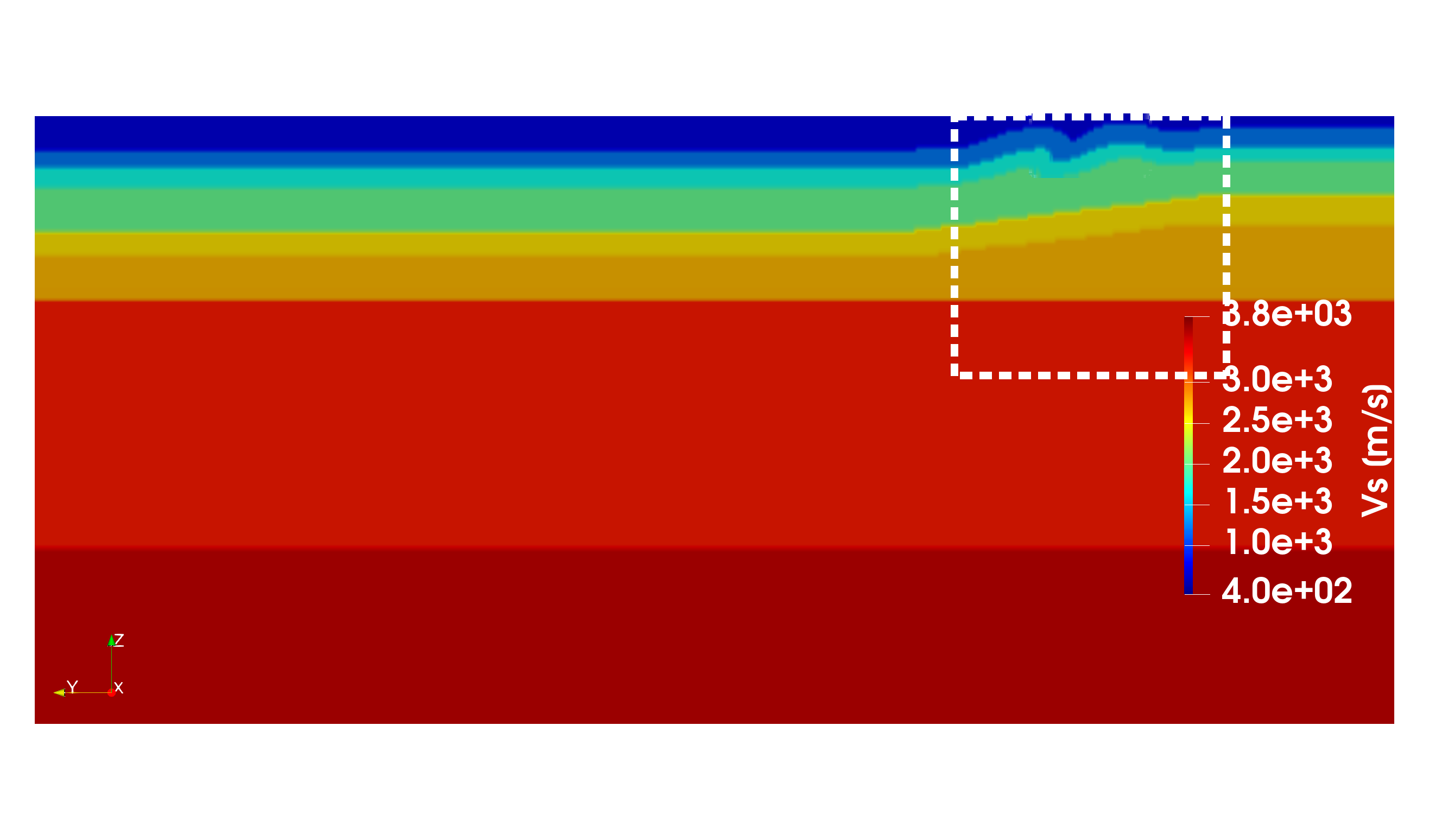}
    \caption{ZR model, north--south section.}
    \label{fig:ZR_AA_SEM}
  \end{subfigure}
  \hfill
  \begin{subfigure}[t]{0.49\textwidth}
    \centering
    \includegraphics[width=\textwidth]{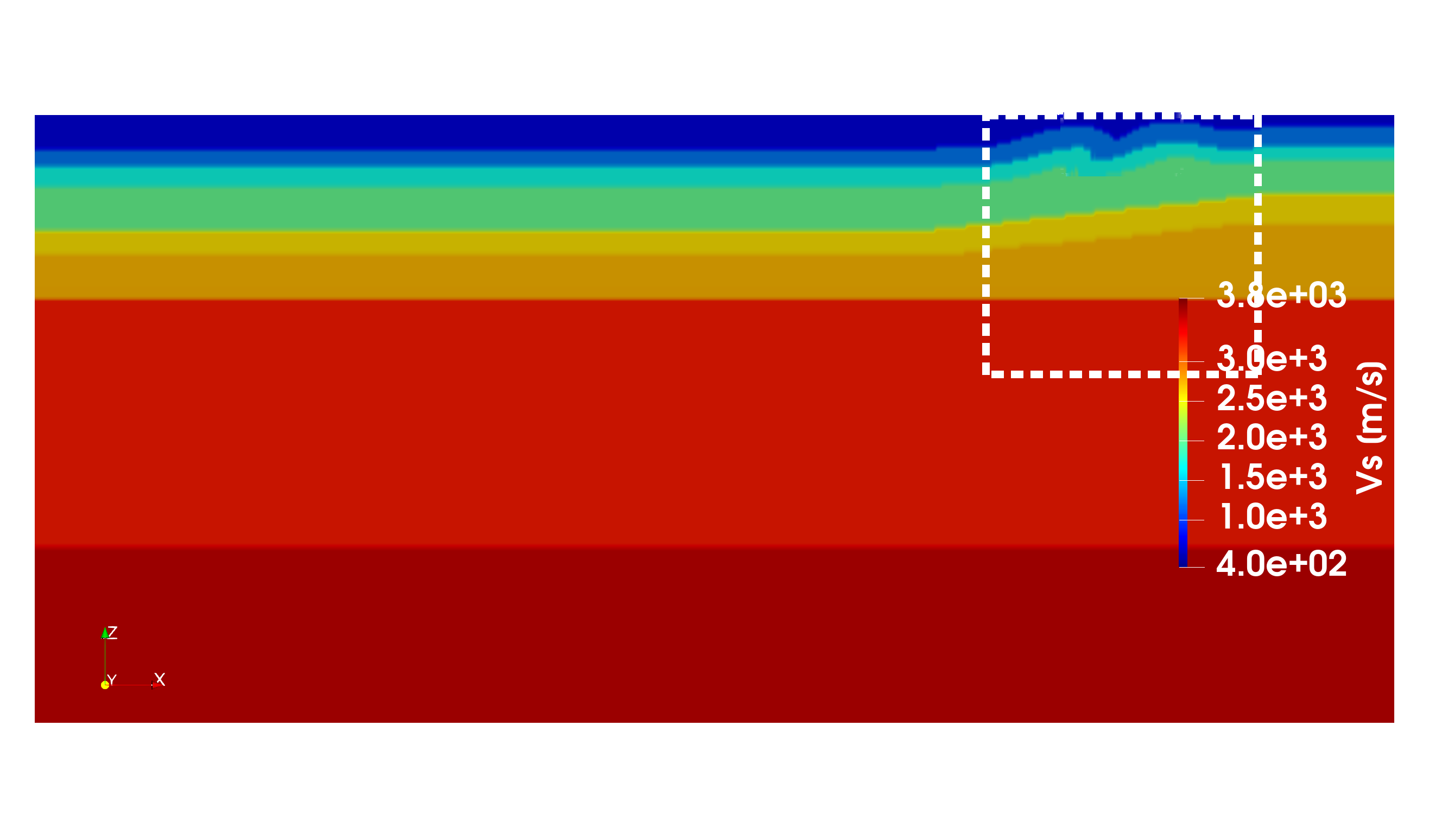}
    \caption{ZR model, east--west section.}
    \label{fig:ZR_BB_SEM}
  \end{subfigure}
  \caption{Reference shear-wave velocity on vertical sections through the Kashiwazaki--Kariwa plant, taken from the $48\times48\times22.5$\,km regional model of \citet[fig.~2.5]{korres2021}. The white dashed square is the SEM3D domain of this study: 9.6\,km horizontally and 9.6\,km in depth, from the free surface downward, centred on the plant. The colour scale is $V_\mathrm{S}$ in m\,s$^{-1}$.}
  \label{fig:geological_profiles}
\end{figure}

The surrogate training database is built from three three-dimensional geological models of the KKNPP region, labelled $\mathrm{Z}$, $\mathrm{R}$ and $\mathrm{ZR}$ (Fig.~\ref{fig:geological_profiles}). These models follow the regional materials presented by \citet{Korres2024METIS}, cropped to a $9.6\,\mathrm{km}$ cube centred on the plant and resampled on the SEM grid ($32\times 32\times 32$ nodes). Model $\mathrm{Z}$ includes the folded near-surface structure beneath the plant; model $\mathrm{R}$ is a more complex regional geology without that local fold and with a softer
near-surface profile; model $\mathrm{ZR}$ combines the folded upper part of $\mathrm{Z}$ with the deeper regional structure of $\mathrm{R}$. For each sample, one of $\{\mathrm{Z},\mathrm{R},\mathrm{ZR}\}$ is drawn at random, so that the database covers these three reference configurations rather than a single geological template.

Geometric uncertainty around each reference model is introduced by a random but controlled deformation of the layer interfaces. Each interface mesh is expanded in the eigenmodes of its Laplace--Beltrami operator \citep{reuter2006laplace}. These modes are the natural vibration modes of the interface mesh. Interfaces are ordered from shallow to deep and indexed by $i$. Each interface is discretised with $32\times32$ nodes, and the deformation uses the 1024 Laplace--Beltrami modes of that mesh. The modes form a basis $\mathbf{B}$. Mode $k$ has eigenvalue $\lambda_k$: a low eigenvalue corresponds to a broad, smooth fold, and a high eigenvalue to a short, local undulation.

On each interface, a fluctuation $\boldsymbol{g}=(g_x,g_y,g_z)$ is built independently in the three directions as a linear combination of these modes. With $\alpha_k$ the coefficient of mode $k$ and $\sigma_k$ its standard deviation,

\begin{equation}
  \boldsymbol{g} = \mathbf{B}\,\boldsymbol{\alpha},
  \qquad
  \alpha_k \sim \mathcal{N}\!\left(0,\sigma_k^{2}\right),
  \qquad
  \sigma_k = \frac{1}{\lambda_k}.
\end{equation}

Because $\sigma_k$ decreases as $\lambda_k$ increases, most of the amplitude is carried by the smooth modes. The coefficients $\alpha_k$ are the random part of the deformation. The scaling below fixes its size in metres.

The horizontal components are first brought to a common magnitude and then expressed as a displacement. Let $L=9.6$\,km be the side of the square horizontal window, and let $N$ be the number of nodes on the interface. The root-mean-square of the nodal values of $g_{x,i}$ is
\begin{equation}
  \mathrm{RMS}(g_{x,i})
  =
  \sqrt{\frac{1}{N}\sum_{n=1}^{N}(g_{x,i})_{n}^{2}},
\end{equation}
and likewise for $g_{y,i}$. At each node,
\begin{equation}
  x = x_{\mathrm{ref},i} + g_{x,i}\,\frac{0.02\,L}{\mathrm{RMS}(g_{x,i})},
  \qquad
  y = y_{\mathrm{ref},i} + g_{y,i}\,\frac{0.02\,L}{\mathrm{RMS}(g_{y,i})}.
\end{equation}

The root-mean-square horizontal displacement is therefore $0.02\,L=192$\,m in both directions, which is a gentle lateral warp of the reference surface. Each node keeps its reference depth during this move, so the nodes no longer lie on the original grid. The depth $z_i^{(xy)}(x,y)$ is that reference depth interpolated back onto the fixed horizontal grid.

The vertical displacement is added to $z_i^{(xy)}$. It is the sum of a fold common to the whole stack and a smaller fold that belongs to interface $i$ alone. The vertical modal field of the interface is first scaled to a unit peak,
\begin{equation}
  \hat{g}_{z,i} = \frac{g_{z,i}}{\max|g_{z,i}|}.
\end{equation}

The common shape $G$ is the normalised average of these fields over the $N_I$ interfaces of the model,

\begin{equation}
  G_0 = \frac{1}{N_I}\sum_{i=1}^{N_I}\hat{g}_{z,i},
  \qquad
  G = \frac{G_0}{\max|G_0|}.
\end{equation}

One amplitude is drawn per sample, $A\sim\mathcal{U}(100\,\mathrm{m},\,300\,\mathrm{m})$. Interface $i$ receives
\begin{equation}
  A_i = \min\!\left(A,\, 0.3\,h_i\right),
\end{equation}
where $h_i$ is the median native thickness of the layer beneath the interface. The deformed depth is
\begin{equation}
  z_i = z_i^{(xy)} + A_i\, G + 0.15\, A_i\, \hat{g}_{z,i}.
\end{equation}

The term $A_i G$ is the common fold, and the term $0.15\,A_i\,\hat{g}_{z,i}$ is the smaller fold. After this displacement, wherever a layer is present the deeper interface is kept at least 300\,m below the one above it. This distance is the grid spacing, so every layer that exists stays in stratigraphic order and is at least one cell thick. Where the reference model has no layer, the two interfaces stay coincident.

Independently of the geometry, the mean layer $V_\mathrm{S}$ is shifted by a uniform perturbation of $\pm 200\,\mathrm{m\,s^{-1}}$, and spatially correlated heterogeneities are added inside each sedimentary layer following the HEMEW$^S$-3D protocol \citep{lehmann2024essd}. For every layer, the correlation lengths $(\ell_x,\ell_y,\ell_z)$ are drawn independently from $\{1.5,3.0,4.5,6.0\}\,\mathrm{km}$, and the coefficient of variation is sampled from a Gaussian of mean $0.05$ and standard deviation $0.02$. For the sedimentary velocities used here, these lengths correspond to the long-wavelength part of the resolved band, so the heterogeneities mainly represent large-scale velocity variations. After the layer shift and the heterogeneities are applied, $V_S$ is bounded below by 800~m\,s$^{-1}$ everywhere in the model. The resulting three-dimensional $V_\mathrm{S}$ cube is the geology input of SEM3D and of MIFNO. Source parameters (position, strike, dip, rake) are sampled by Latin Hypercube sampling over the ranges in Table~\ref{tab:mech}.

\begin{table}
  \centering
  \caption{Parameter variability of the KKNPP SEM3D database.}
  \label{tab:mech}
  \begin{tabular}{lll}
    \toprule
    Parameter & Range / value & Sampling \\
    \midrule
    Geology model
      & $\{\mathrm{Z},\mathrm{R},\mathrm{ZR}\}$
      & Discrete uniform \\
    Layer $V_\mathrm{S}$
      & $\max\left(V_{S,\mathrm{ref}}+\mathcal{U}(-200,200),\,800\right)$ m\,s$^{-1}$
      & Independent per layer \\
    Correlation lengths $(\ell_x,\ell_y,\ell_z)$
      & $\{1.5,3.0,4.5,6.0\}$\,km
      & Discrete uniform \\
    Coefficient of variation
      & $\mathcal{N}(0.05,0.02^{2})$
      & Independent per layer \\
    Source position $(x_\mathrm{s},y_\mathrm{s},z_\mathrm{s})$
      & $[2,7.6]\times[2,7.6]\times[-8,-4]$\,km
      & Uniform \\
    Strike, dip, rake
      & $[0^\circ,360^\circ]\times[0^\circ,90^\circ]\times[0^\circ,360^\circ]$
      & Uniform \\
    Seismic moment $M_0$
      & $2.47\times10^{16}$\,N\,m
      & Fixed \\
    $V_\mathrm{P}/V_\mathrm{S}$
      & $1.7$
      & Fixed for all layers \\
    \bottomrule
  \end{tabular}
\end{table}

The scalar moment is fixed at $M_0 = 2.47\times10^{16}$\,N$\cdot$m so that every sample has the same point-source earthquake and MIFNO learns the response to variations of the geology, the hypocentre and the focal mechanism. A different moment, carried by a new source time function, would require deconvolving the original source time function from the MIFNO prediction; this postprocessing is not treated in this work. For a larger earthquake with the source close to the site, a finite-fault description becomes necessary. In the present work, the simulations retain a double-couple point source with a fixed moment.

\subsection{SEM3D numerical model}
\label{sec:sem3d}

Reference ground motions are computed with SEM3D \citep{sem3d}, a spectral-element solver for elastic wave propagation. The computational domain is the $9.6\,\mathrm{km}$ cube introduced above, discretised into $32\times32\times32$ hexahedral elements with spacing $\Delta x=\Delta y=\Delta z=0.3\,\mathrm{km}$. Within each element, the solution is expanded on $10\times10\times10$ Gauss--Lobatto--Legendre (GLL) points. Perfectly Matched Layers (PMLs) \citep{komatitsch2003pml} of thickness $\Delta x$ absorb outgoing waves on the lateral and bottom boundaries; the top face is a free surface.

Time integration uses a velocity-based Newmark scheme ($\alpha=0.5$, $\beta=0.5$, $\gamma=1$) with a Courant number of $0.2$. Each run covers $6.4\,\mathrm{s}$ of physical time, long enough to capture the main $P$ and $S$ arrivals and the near-site coda.

For every sample, a pointwise double-couple source is placed in the domain with location and orientation taken from Table~\ref{tab:mech}. The seismic moment grows in time as $M_0\,s(t)$, with $s(t)=1-(1+t/\tau)\,e^{-t/\tau}$ and $\tau=0.1$~s. Three-component velocity seismograms are recorded on a regular $32\times32$ free-surface grid. Each sample used 500 CPU cores and about 9\,min of wall-clock time, including formatting for machine-learning training.

The lowest shear-wave velocity in the database is fixed at 800~m\,s$^{-1}$ (Section~\ref{sec:geology}). With 10 GLL points per element of 300~m, the S-wave field is resolved up to $f_{\max}\approx5$~Hz. Goodness-of-fit scores and intensity measures are therefore evaluated on the 0--5~Hz band
(Section~\ref{sec:metrics}), so that $5\,\mathrm{Hz}$ is the upper edge of that comparison, as in the $0.1$--$5\,\mathrm{Hz}$ comparison of \citet{gatti2018sdee}.

\begin{figure}
  \centering
    \begin{subfigure}[t]{0.49\textwidth}
    \centering
    \includegraphics[width=\textwidth]{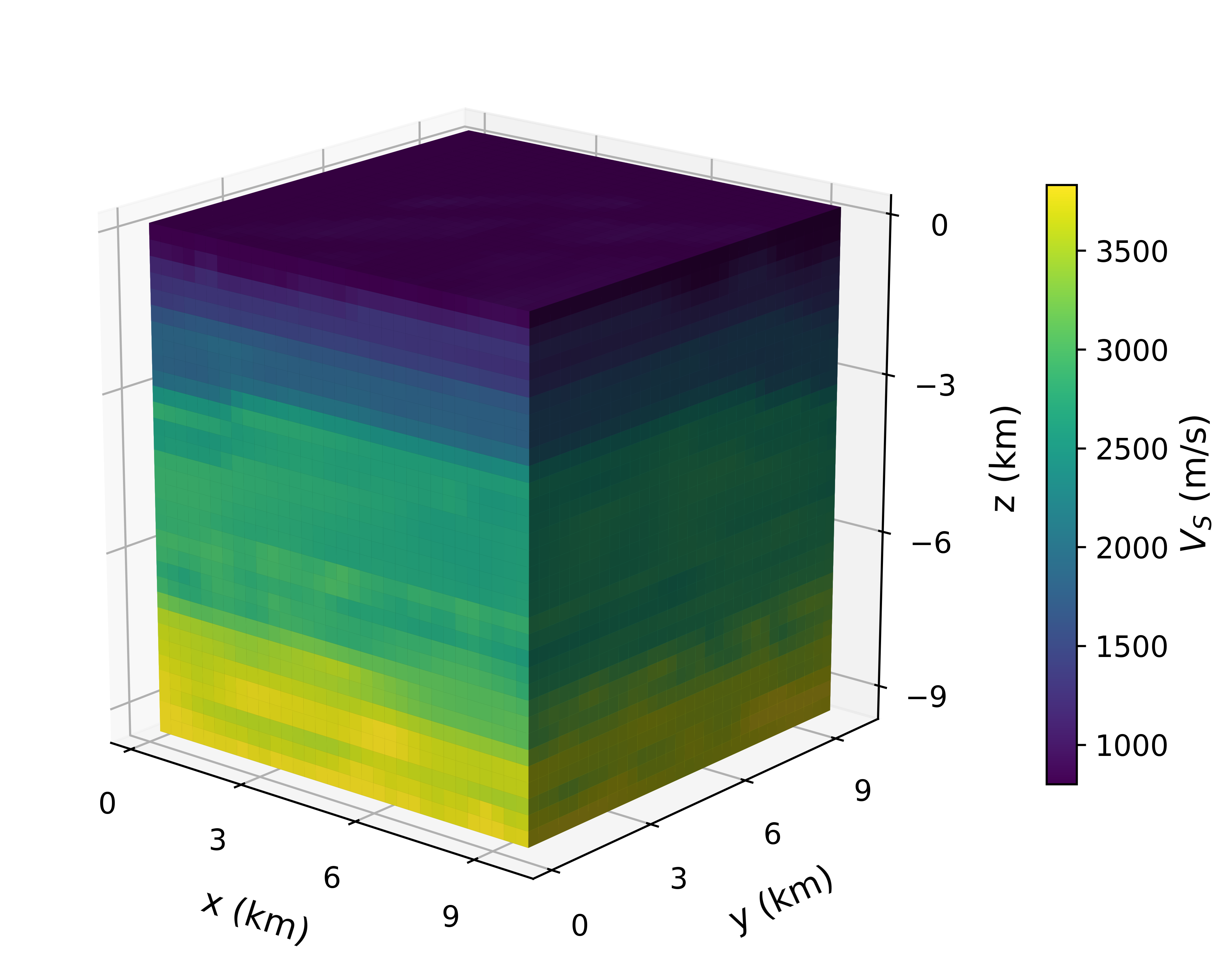}
    \caption{}
    \label{fig:sample_20_geology}
  \end{subfigure}
  \hfill
  \begin{subfigure}[t]{0.37\textwidth}
    \centering
    \includegraphics[width=\textwidth]{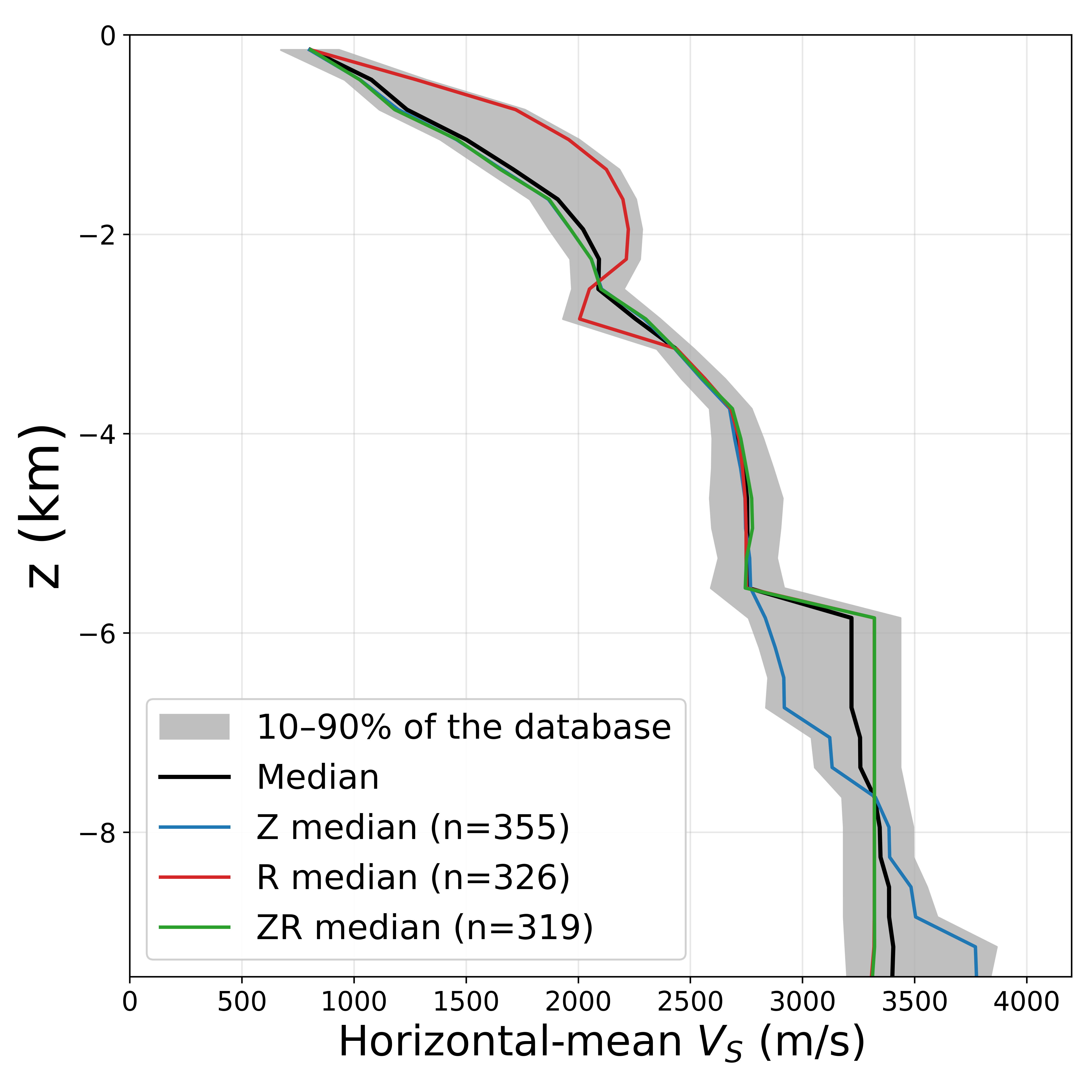}
    \caption{}
    \label{fig:mean_vs_along_z}
  \end{subfigure}
  \caption{Shear-wave velocity in the KKNPP database:
  (a)~Geology for a test sample.
  (b)~Horizontal-mean $V_\mathrm{S}$ versus depth over the 1000 samples.
  The grey band is the 10--90\% range, the black curve is the median, and the coloured curves are the medians of the Z, R, and ZR models.}
  \label{fig:mean_vs}
\end{figure}

\subsection{Validation metrics}
\label{sec:metrics}

To systematically evaluate agreement between surrogate predictions and SEM3D reference solutions, we employ the envelope and phase goodness-of-fit (GOF) criteria introduced by \citet{kristekova2009gof}. Each three-component seismogram is compared to its reference in the time--frequency domain (continuous wavelet transform): the \emph{envelope GOF} (EG) measures agreement of the amplitude envelope, and the \emph{phase GOF} (PG) measures agreement of the oscillatory phase and arrival timing. Each score lies between 0 and 10. On the scale of \citet{kristekova2009gof}, a value above 8 is read as excellent, a value from 6 to 8 as good, a value from 4 to 6 as fair, and a value below 4 as poor.

Pointwise discrepancies are reported as a relative mean absolute error (rMAE) and a relative root-mean-square error (rRMSE) \citep{lehmann2024essd,lehmann2025mifno}. For each component the residual is divided by the reference amplitude, then averaged over time, over the three components, and over the surface sensors. Spectral agreement is summarised by the relative frequency bias in three bands, $\mathrm{rFFT}_\mathrm{low}$ ($0$--$1$\,Hz), $\mathrm{rFFT}_\mathrm{mid}$ ($1$--$2$\,Hz), and $\mathrm{rFFT}_\mathrm{high}$ ($2$--$5$\,Hz), defined as the relative difference between predicted and reference Fourier amplitudes in each band.

\section{Surrogate modeling framework and MIFNO}
\label{sec:surrogate}

\subsection{Limitations of classical surrogate models}
\label{sec:classical}

Several surrogate strategies have been used to approximate seismic wave propagation at lower cost than full 3D simulations. Gaussian Processes (GP) represent outputs through a mean and a covariance function \citep{williams2006gp}. In seismology they have mainly been applied to
interpolate wavefields for a fixed geological model \citep{henderson2023gp,tamhidi2021gp}, or to predict scalar intensity measures such as spectral acceleration or peak ground motion \citep{alimoradi2015ml,lacour2023}. Using GPs for full three-component time histories over many sensors and uncertain 3D geology quickly becomes intractable, which limits their use for the present task.

Polynomial Chaos Expansion (PCE) \citep{sudret2008pce} has been used for sensitivity analysis and for scalar quantities such as peak ground displacement \citep{cruzjimenez2018pce,sochala2020rom}. It generally does not return complete seismograms and often needs a separate expansion at each spatial location.

Reduced-order models project the solution onto a low-dimensional basis (PCA, POD, or modal decomposition). \citet{rekoske2023rom} used a ROM to predict physics-based  peak ground velocity (PGV) maps in real time, but the reduced basis remains tied to the geological model used to build it and does not transfer readily to new 3D structures.

These limitations motivate implementing neural operators that learn mappings between physical inputs and elastodynamic solutions for varying 3D geology and source parameters.

\subsection{Scientific machine learning alternatives}
\label{sec:sciml}

Scientific machine learning supplies architectures that accept a high-dimensional physical field and return a full waveform. The published seismic applications differ in the input they accept. Recurrent networks have been trained for short-horizon forecasting \citep{datta2022deepshake}. Generative adversarial networks synthesise seismograms \citep{gatti2020gan,marano2024gan}, usually without a three-dimensional velocity model. Convolutional encoders have been trained to turn a geological image into a time--depth section \citep{moseley2020cnn}. Physics-informed networks (PINNs) \citep{raissi2019pinn} place the wave equation in the training loss. They remain difficult to optimise, and a new configuration generally requires a new training run \citep{cheng2025meta}.

Operators act on functions rather than on a fixed input vector. DeepONet \citep{lu2021deeponet} separates that task into a branch for the input function and a trunk for the output coordinates  \citep{aldirany2024deeponet}. When the geology is a large three-dimensional field, the branch encoding limits the accuracy. The Fourier neural operator (FNO) \citep{li2020fno} learns the mapping from a Fourier representation, which suits propagating waves. \citet{lehmann2024ffno}  first applied its factorised form, F-FNO, to three-dimensional seismograms on HEMEW$^S$-3D database.

\subsection{Fourier neural operator and MIFNO architecture}
\label{sec:mifno}

Following \citet{li2020fno}, an input field $\mathbf{v}$ is updated by a kernel integral,
\begin{equation}
  \kappa(\mathbf{v}) = \int \kappa_\psi(\mathbf{x},\mathbf{y})\,\mathbf{v}(\mathbf{y})\,\mathrm{d}\mathbf{y}.
\end{equation}
The convolution theorem turns that integral into a product of Fourier coefficients,
\begin{equation}
  \kappa(\mathbf{v}) = \mathcal{F}^{-1}\!\bigl(\mathbf{R}_\psi \cdot \mathcal{F}(\mathbf{v})\bigr),
\end{equation}
where $\mathcal{F}$ and $\mathcal{F}^{-1}$ are the forward and inverse transforms and the complex tensor $\mathbf{R}_\psi$ holds the trained coefficients. Layer $l$ then adds a local correction to its input,
\begin{equation}
  \mathbf{v}_{l+1} = \mathbf{v}_l + \mathrm{MLP}\!\bigl(\kappa_l(\mathbf{v}_l)\bigr),
\end{equation}
with $\mathrm{MLP}(\kappa)=\mathbf{W}_2\sigma(\mathbf{W}_1\kappa+\mathbf{b}_1)+\mathbf{b}_2$. Here $\mathbf{W}_1$ and $\mathbf{W}_2$ are learnable weight matrices, $\mathbf{b}_1$ and $\mathbf{b}_2$ are bias vectors, and $\sigma$ is the pointwise ReLU activation, $\sigma(z)=\max(z,0)$.

The factorised operator \citep{tran2021ffno} replaces the single three-dimensional transform by the sum of three one-dimensional transforms, one along each coordinate,
\begin{equation}
  \kappa(\mathbf{v}) =
  \mathcal{F}^{-1(1)}\!\bigl(\mathbf{R}_{\psi,(1)}\cdot\mathcal{F}^{(1)}(\mathbf{v})\bigr)
  + \mathcal{F}^{-1(2)}\!\bigl(\mathbf{R}_{\psi,(2)}\cdot\mathcal{F}^{(2)}(\mathbf{v})\bigr)
  + \mathcal{F}^{-1(3)}\!\bigl(\mathbf{R}_{\psi,(3)}\cdot\mathcal{F}^{(3)}(\mathbf{v})\bigr).
\end{equation}

\begin{figure}
  \centering
  \includegraphics[width=0.95\linewidth]{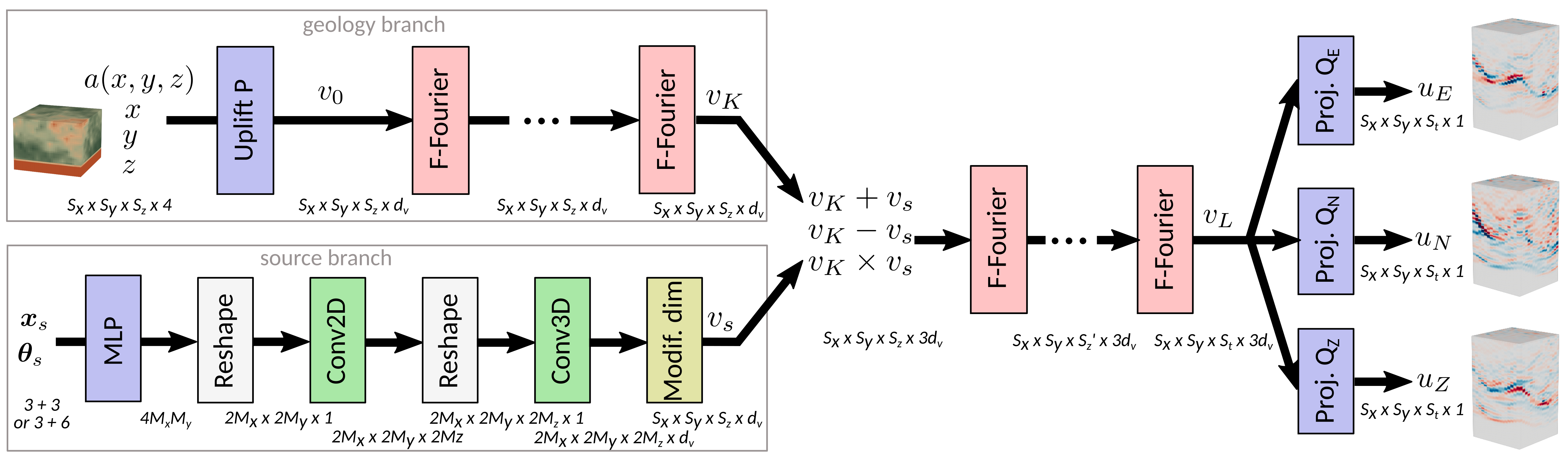}
  \caption{MIFNO architecture: Three-dimensional inputs are processed through two branches, then combined via factorized Fourier layers to predict the surface velocity wavefields. Adapted from \citet{lehmann2025mifno}.}
  \label{fig:mifno}
\end{figure}

MIFNO \citep{lehmann2025mifno} gives this operator a second input, so that the prediction can change with the source (Figure~\ref{fig:mifno}). One branch receives the shear-wave velocity $a(\mathbf{x})$ and the coordinates $\mathbf{x}=(x,y,z)$, and passes that field through the factorised layers, with a fixed number of Fourier modes and normalised linear weights. The other branch receives the hypocentre $(x_s,y_s,z_s)$ and the strike, dip, and rake, and places that vector on the same grid at a chosen layer. The two fields are combined by addition, subtraction and multiplication. The three results are concatenated and passed through further factorised layers. A last projection returns the east, north, and vertical velocity on the $32\times32$ surface grid for 320 time steps.

\subsection{Pretraining on HEMEW$^S$-3D}
\label{sec:hemews}

The starting weights come from HEMEW$^S$-3D \citep{lehmann2024essd}, a set of 30{,}000 SEM3D simulations in which each geology is a stack of horizontal layers plus a correlated random field, and the source location and orientation are drawn at random. That set does not contain the folded interfaces of Figure~\ref{fig:geological_profiles}, so the pretrained operator is adapted on the KKNPP simulations by site-specific fine-tuning \citep{lehmann2023neurips} before it is used at the site.

\section{MIFNO training protocol}
\label{sec:training}

The KKNPP database contains 1000 simulations: 800 for training, 100 for validation, and 100 held out for testing. The pretrained MIFNO checkpoint from HEMEW$^S$-3D \citep{lehmann2024essd,lehmann2025mifno} is fine-tuned on the training set. The network contains $\sim 3.4\times 10^{6}$ trainable parameters. The objective function is the mean $L_1$ reconstruction error between predicted and reference three-component surface velocity waveforms (320 time steps at $\Delta t=0.02$\,s). Optimisation uses Adam with learning rate $10^{-4}$, batch size 8, and 300 epochs on four NVIDIA A100 GPUs ($\sim 2$\,h training wall time). Inference on a single KKNPP scenario requires $\sim 0.037$\,s on one GPU of the same type. The three training strategies below are compared on this split, and the reported scores are computed on the 100 test simulations.

\begin{enumerate}
  \item \textbf{Direct fine-tuning:}
  The HEMEW$^S$-3D checkpoint is fine-tuned on the 800-sample KKNPP training set with the hyperparameters above.
  \item \textbf{Training from scratch:}
  An identical MIFNO is trained on the same 800 samples. Architecture and hyperparameters match direct fine-tuning, only the initial weights are random. This isolates the benefit of transfer learning.

\item \textbf{Chained fine-tuning:}
 Cumulative learning is tested by progressing from a simpler database to the full KKNPP set of Section~\ref{sec:geology}. The practical interest is whether this staged adaptation can reach a similar accuracy with fewer samples of the complex database than direct fine-tuning or training from scratch.
    \begin{enumerate}
      \item \textbf{Stage~1 (simple database):}
      Fine-tune the HEMEW$^S$-3D checkpoint on SEM3D simulations of the single reference geology~$\mathrm{Z}$. This database contains 800 samples for training and 100 for validation. Layer interfaces are kept fixed and no intra-layer heterogeneities are added. For each sample, the mean layer $V_\mathrm{S}$ values are drawn by uniform sampling around the~$\mathrm{Z}$ reference profile, while source parameters follow Table~\ref{tab:mech}.
      This stage was already reported by \citet{bakhkhakh:hal-05713609}. The resulting weights are the starting point of Stage~2.
      \item \textbf{Stage~2 (complex database):}
      Starting from the best Stage~1 weights, further fine-tune MIFNO on the KKNPP training set of Section~\ref{sec:geology} ($\mathrm{Z}/\mathrm{R}/\mathrm{ZR}$, LBO deformations, and intra-layer heterogeneities), using the same hyperparameters as direct fine-tuning.
    \end{enumerate}
\end{enumerate}

\section{Results and validation}
\label{sec:results}

This section assesses MIFNO predictions at KKNPP in two complementary steps. First, a comparison of PGA with an empirical GMPE provides a fast plausibility check that simulated amplitudes remain within the scatter expected for Japan. Second, 
we evaluate waveform agreement with SEM3D through qualitative comparisons, time--frequency GOF metrics, a training-from-scratch baseline, and chained fine-tuning.

\subsection{Comparison with ground-motion prediction equations}
\label{sec:gmpe}

Following \citet{gatti2017wcee}, we compare peak accelerations with a Japanese attenuation relation. Ground motion prediction equations (GMPEs) give a median peak intensity from magnitude and source--site distance. They are not used here to validate the decay of PGA close to the source, nor the site-specific 3D folding. Both effects lie outside what a distance-only relation can resolve. The check only asks whether the physics-based and surrogate peaks remain inside the empirical amplitude range reported for Japan.
 
We adopt the PGA relation of \citet{fukushima2007}, the study also used by \citet{gatti2017wcee}:
\begin{equation}
  \log_{10}(\mathrm{PGA})  = 0.606\,M + 0.00459\,h - 2.136\log_{10}\!\bigl(R + 0.334\,e^{0.653M}\bigr) + 1.730, \label{eq:fukushima_pga}
\end{equation}
where PGA is in cm\,s$^{-2}$, $M=4.9$ is the magnitude entered in the relation for the fixed moment $M_0=2.47\times10^{16}$\,N\,m, $R$ is the hypocentral distance in km, and $h$ is the focal depth in km. \citet{fukushima2007} define the distance to the fault plane. Here the source is a point source, and the rupture size of an event of this moment is small compared with the source--station distances, so the hypocentral distance is used. The median curve uses $h=5.79$\,km, the depth of the double-couple source in this example. The $\pm\sigma$ bounds are drawn about the median. The standard deviation of $\log_{10}(\mathrm{PGA})$ is $\sigma=0.317$ \citep{fukushima2007}. Horizontal PGA$_\mathrm{H}$ is computed at the $32\times32$ free-surface sensors by differentiating in time the velocity band-pass filtered between 0.1 and 5.0\,Hz, as the geometric mean of the peak absolute horizontal accelerations \citep{gatti2017wcee}. The same procedure is applied to the predictions of the MIFNO trained by direct fine-tuning (Section~\ref{sec:training}).

\begin{figure}
  \centering
  \includegraphics[width=0.8\linewidth]{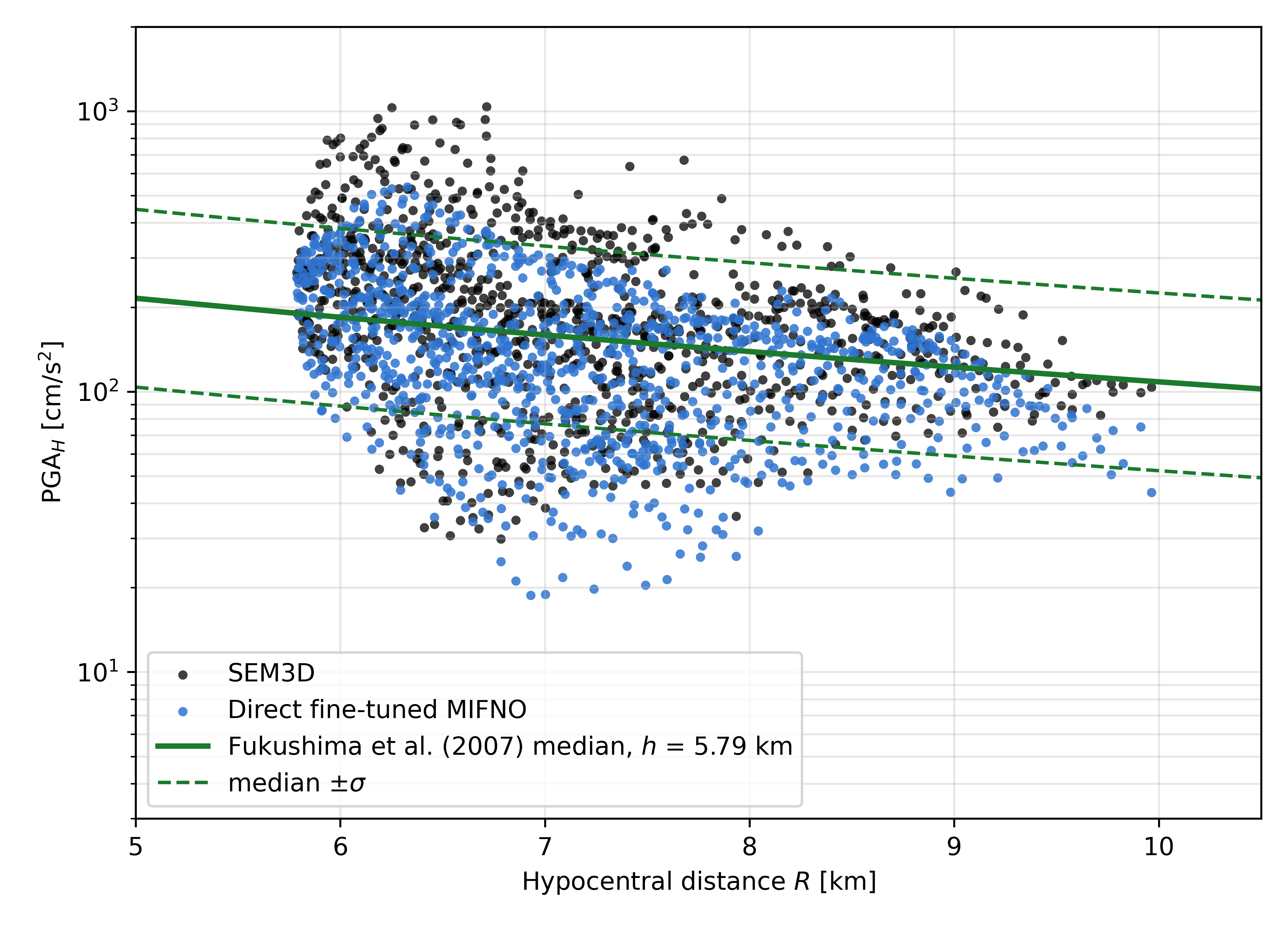}
  \caption{Horizontal geometric-mean PGA$_\mathrm{H}$ for a KKNPP test sample ($M\approx4.9$, $h=5.79$\,km) as a function of hypocentral distance $R$, compared with the Fukushima et al.\ median and $\pm\sigma$ bands \citep{fukushima2007}, following \citet{gatti2017wcee}.}
  \label{fig:gmpe}
\end{figure}

Figure~\ref{fig:gmpe} shows PGA$_\mathrm{H}$ against $R$ for one test sample, with the SEM3D and direct fine-tuned MIFNO values on the same axes, together with the \citet{fukushima2007} median and its $\pm\sigma$ band. The stations lie between $R=5.8$ and $10.0$\,km, and the two clouds cover the same order of amplitude, so the surrogate keeps the SEM3D peak-acceleration level. The MIFNO cloud sits slightly lower, consistent with its negative spectral bias (Table~\ref{tab:metrics}): the median ratio of simulated to GMPE PGA is about 1.16 for SEM3D and 0.90 for MIFNO. For this sample, approximately 73\% of the SEM3D stations and 77\% of the MIFNO stations fall inside the empirical $\pm\sigma$ band. The vertical scatter at a given $R$ is expected, because the radiation pattern and three-dimensional focusing produce spatial variability that a distance-only GMPE cannot represent. This comparison therefore supports the order of magnitude of the amplitudes only. Waveform agreement is still judged by the time--frequency goodness-of-fit analysis below.

\subsection{Qualitative prediction analysis}

\begin{figure}
    \centering
    \begin{subfigure}[t]{\textwidth}
        \centering
        \includegraphics[width=0.9\linewidth]{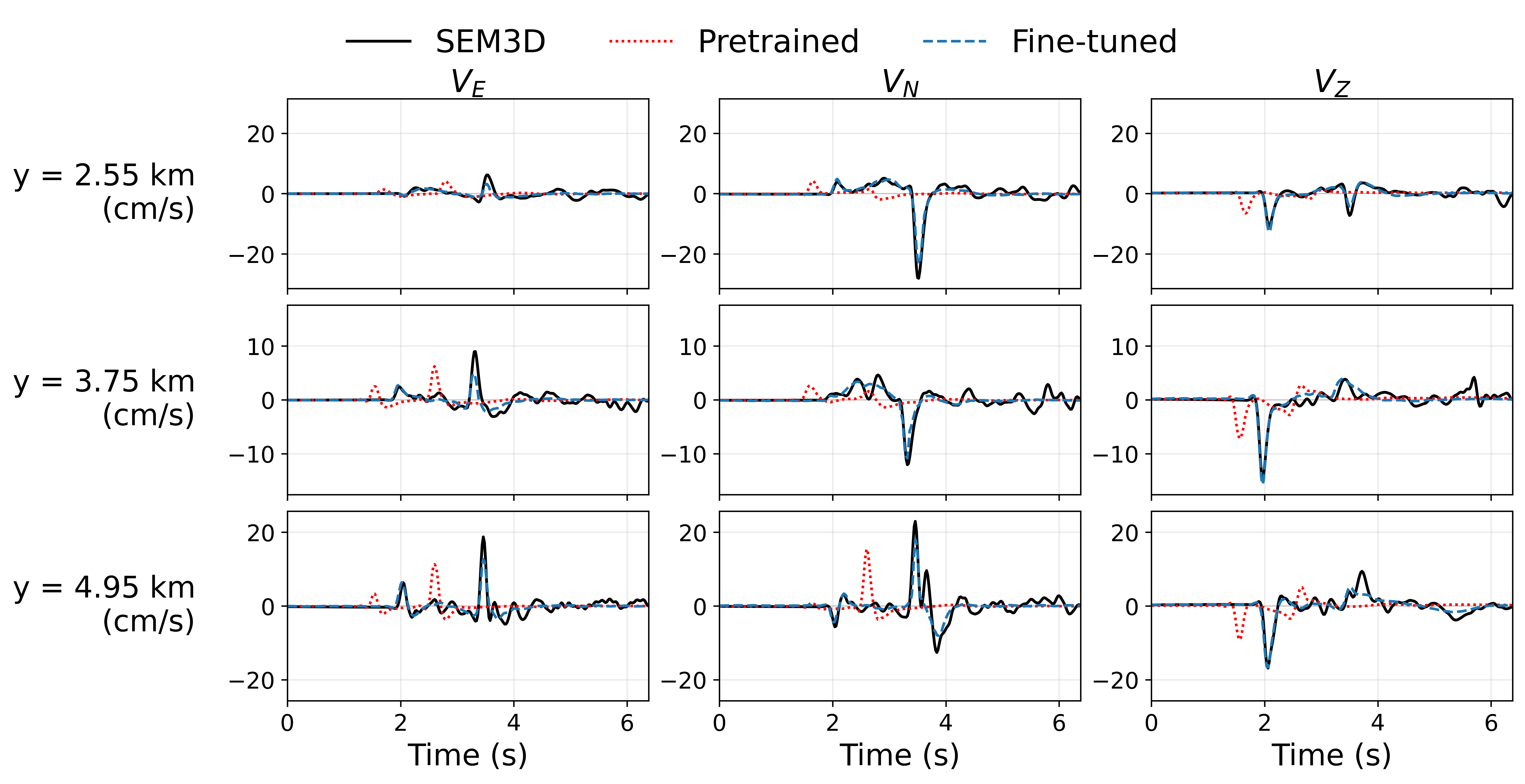}
        \caption{}
        \label{fig:curve_ft}
    \end{subfigure}

    
    \begin{subfigure}[t]{\textwidth}
        \centering
        \includegraphics[width=0.9\linewidth]{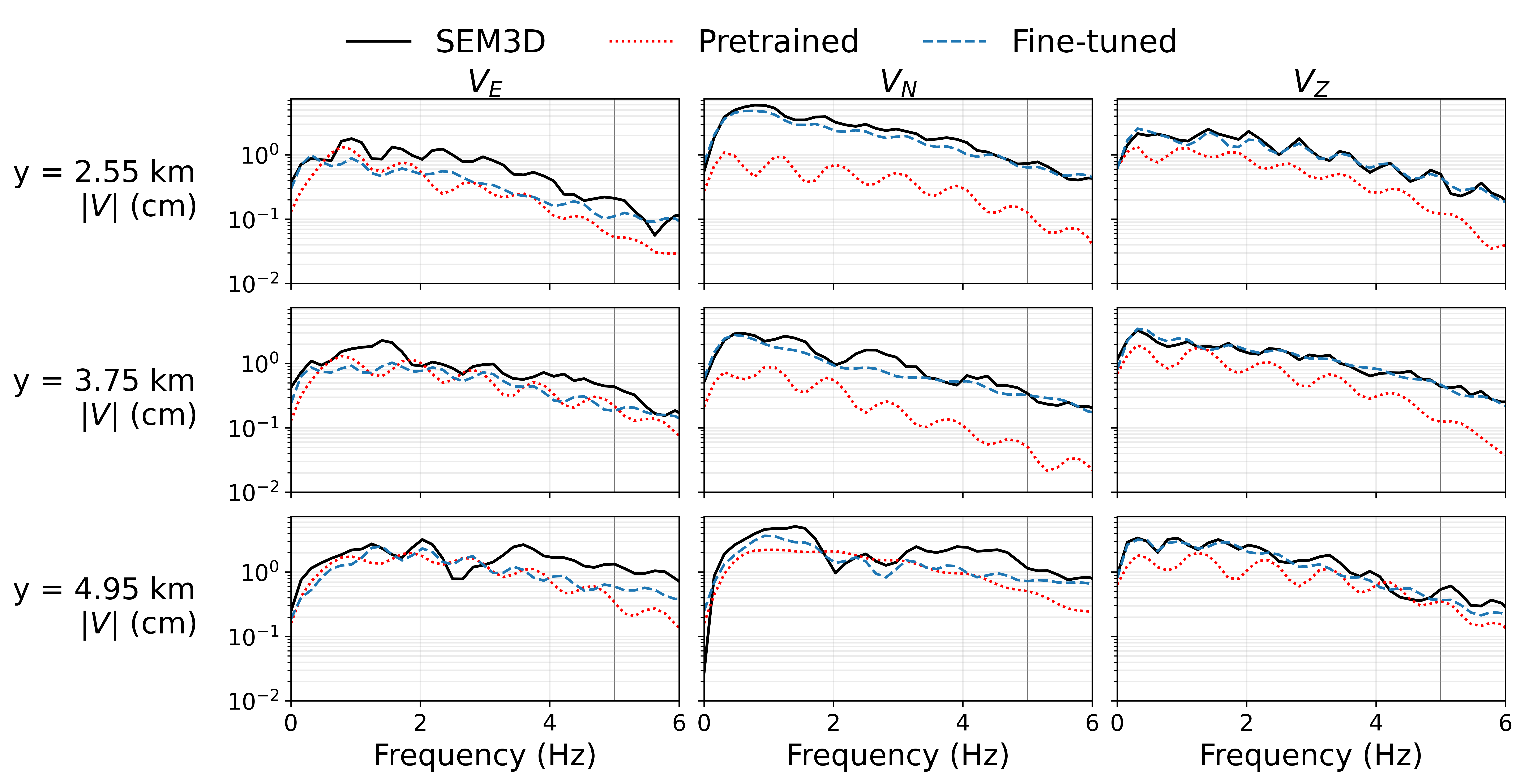}
        \caption{}
        \label{fig:fft_ft}
    \end{subfigure}
    \caption{(a)~Three-component surface velocity at three stations on a north–south line at $x = 4.95$\,km: SEM3D (black), pretrained MIFNO (red dotted), fine-tuned MIFNO (blue dashed). (b)~Corresponding Fourier amplitude spectra.}
    \label{fig:prediction}
\end{figure}

Figure~\ref{fig:prediction} compares the reference SEM3D motion with the pretrained MIFNO, before any fine-tuning on the KKNPP simulations, and with the same operator after that fine-tuning. The source is at $(6.20, 5.53,$ $-5.79)$\,km, with strike $201.0^\circ$, dip $27.1^\circ$, and rake $311.0^\circ$. Panels \ref{fig:curve_ft} and \ref{fig:fft_ft} show the three velocity components and their amplitude spectra at three free-surface stations on a north--south line, at $2.55$, $3.75$ and $4.95$\,km.

The pretrained model, built on stiff layered media, places energy too early and misses the main arrivals, in particular the large north--south peaks. After fine-tuning, timing, polarity and amplitude follow the reference at all three stations, including the two successive arrivals at $y = 4.95$\,km. However, after about $4$\,s, only part of the small coda is recovered. The fine-tuned amplitude spectrum follows the reference through the $0$--$5$\,Hz band and remains below it. The pretrained spectrum is already about half the reference by $1$\,Hz and remains low up to $5$\,Hz.

\begin{figure}
    \centering
    \includegraphics[width=0.9\textwidth]{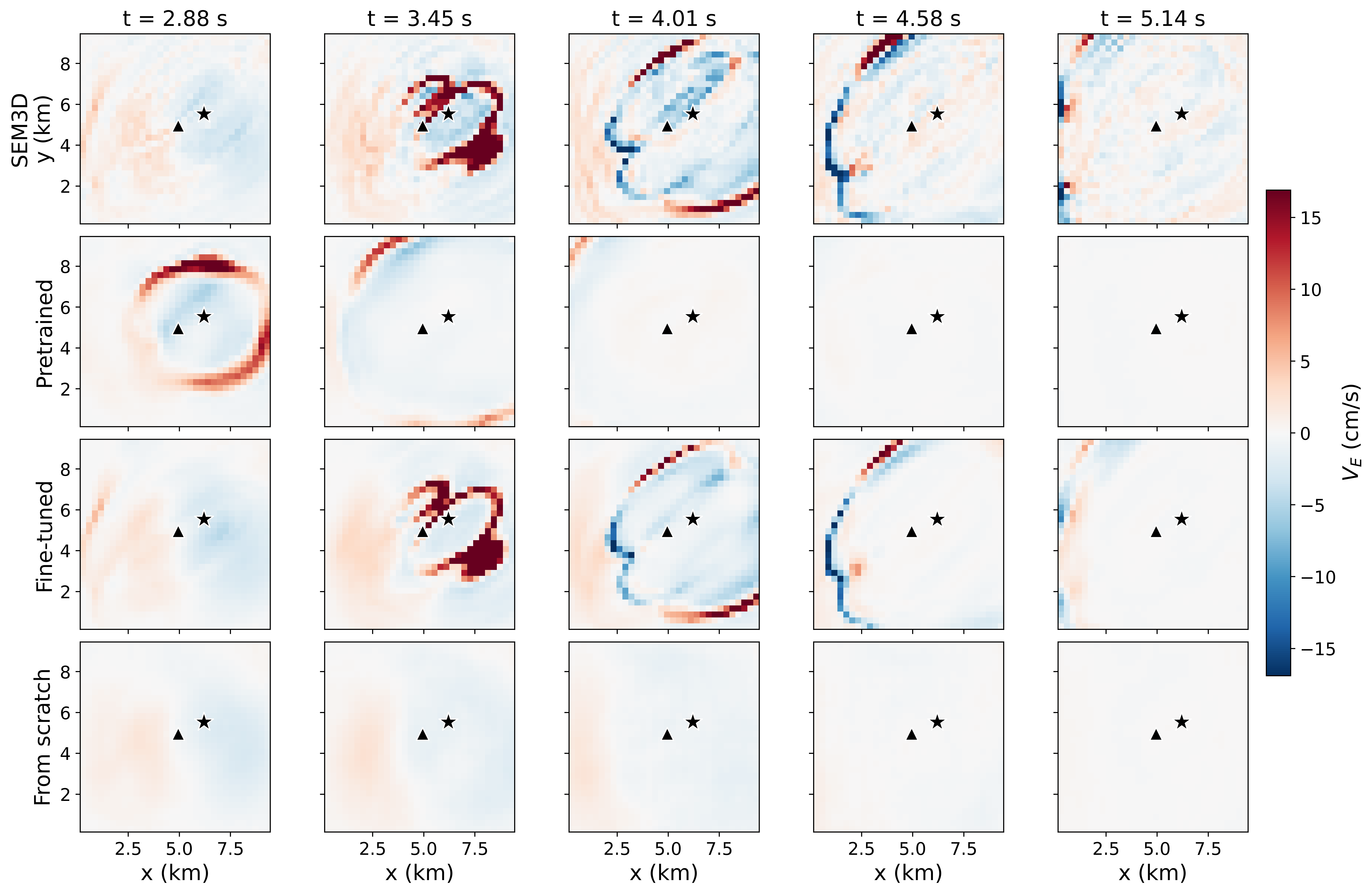}
    \caption{East--west velocity at five times, top to bottom: SEM3D, pretrained, fine-tuned, from scratch. The star marks the source and the triangle the station at $y = 4.95$\,km.}
    \label{fig:vis_ft}
\end{figure}

Spatial wavefield snapshots of the east--west component in Fig.~\ref{fig:vis_ft} confirm that fine-tuning restores the wavefront, the polarity imposed by the source, and the peak amplitude, while the pretrained field forms an early ring near $2.9$\,s and then fades. The model trained from scratch on the same KKNPP samples stays faint on this scale. At the three stations, its largest peak is about one seventh of the SEM3D peak ($4$\,cm\,s$^{-1}$ against $28$\,cm\,s$^{-1}$). This is a consequence of the small training set, since 800 samples are enough to adapt pretrained weights but not to learn the operator from random initialisation.

\subsection{Goodness-of-fit analysis}
\label{sec:gof}

\begin{figure}
    \centering
    \begin{subfigure}[t]{0.49\textwidth}
        \centering
        \includegraphics[width=\textwidth]{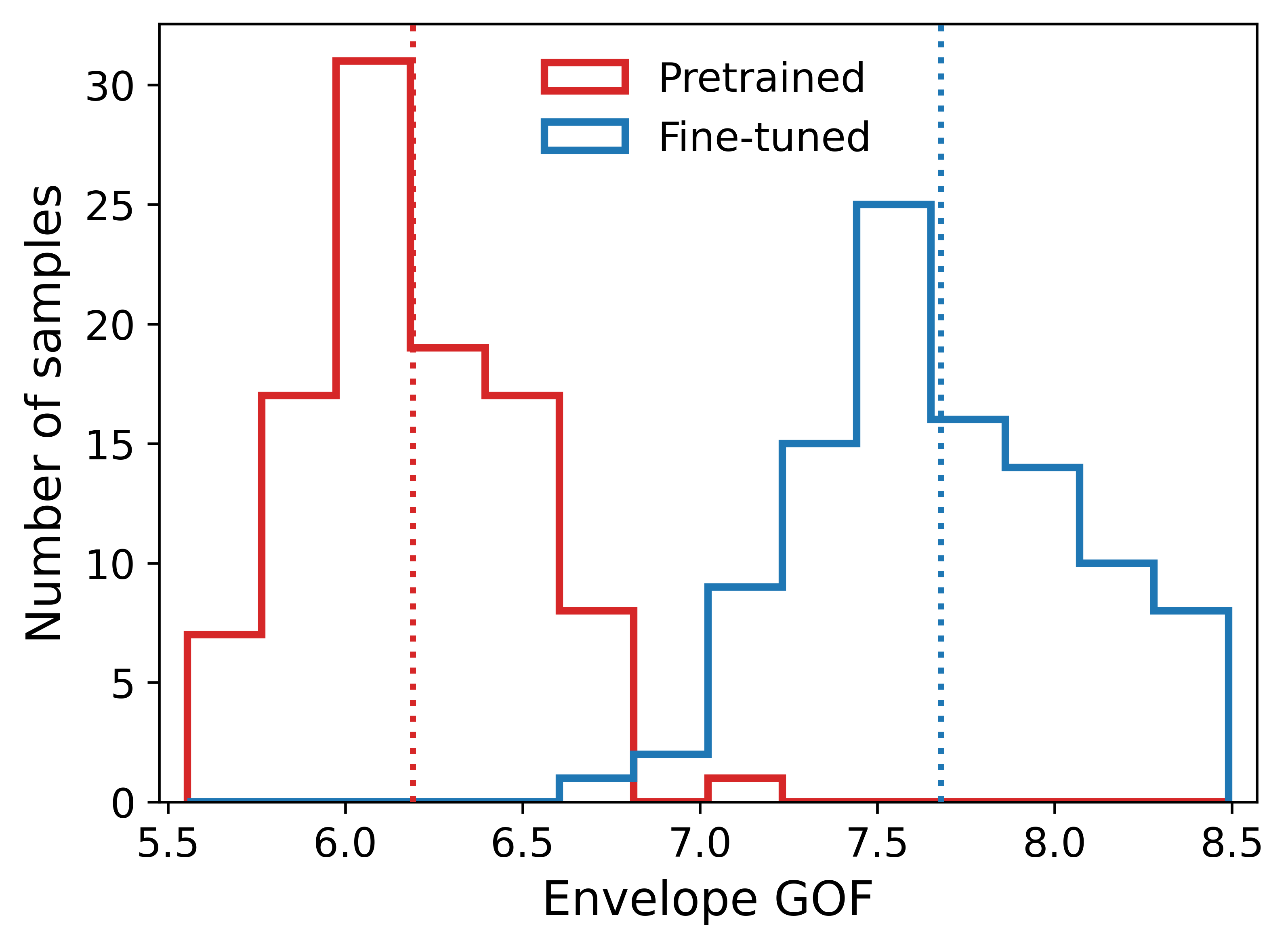}
        \caption{}
        \label{fig:eg_kknpp}
    \end{subfigure}
    \hfill
    \begin{subfigure}[t]{0.49\textwidth}
        \centering
        \includegraphics[width=\textwidth]{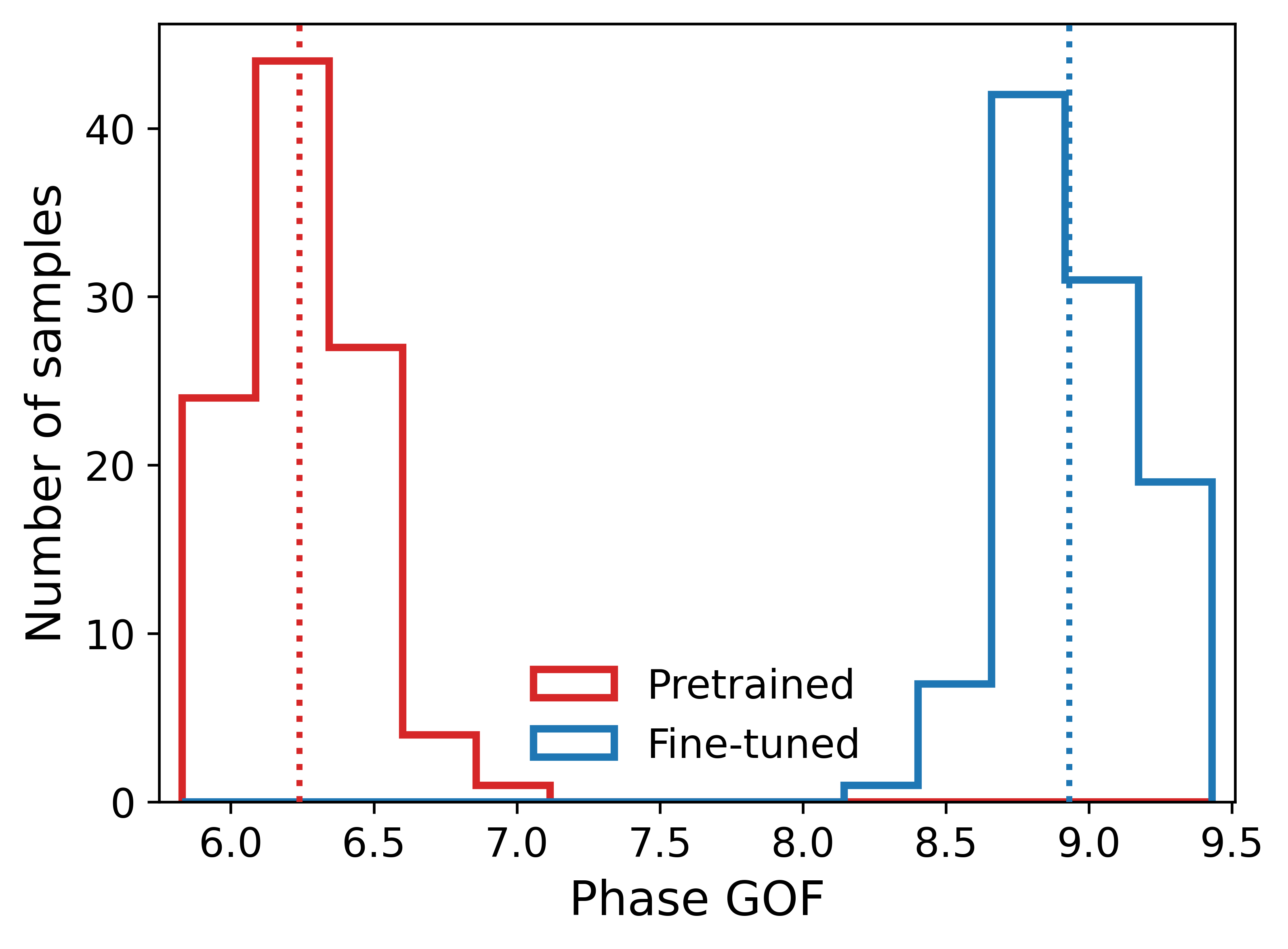}
        \caption{}
        \label{fig:pg_kknpp}
    \end{subfigure}
    \caption{Histograms of envelope (a) and phase (b) GOF on 100 test samples for the pretrained model (red) and the model fine-tuned on 800 KKNPP samples (blue). Dotted lines mark the mean of each distribution.}
    \label{fig:gof_hist}
\end{figure}

Figure~\ref{fig:gof_hist} compares envelope and phase GOF on the 100 test samples for the pretrained model and the model fine-tuned on 800 KKNPP simulations. Pretrained phase scores lie between 5.8 and 6.9 (mean $\mathrm{PG}=6.24\pm0.21$), whereas every fine-tuned sample exceeds 8 (mean $\mathrm{PG}=8.93\pm0.24$) and 34\% exceed 9. Envelope scores rise from $\mathrm{EG}=6.19\pm0.31$ to $\mathrm{EG}=7.68\pm0.38$. The pretrained envelope distribution remains below 7.2. After fine-tuning, every sample exceeds 6 and 22\% exceed 8. Fine-tuning on these 800 site-specific simulations moves the operator from the good range into the excellent range for the phase (Table~\ref{tab:metrics}).

\begin{figure}
    \centering
    \begin{subfigure}[t]{0.8\textwidth}
        \centering
        \includegraphics[width=\textwidth]{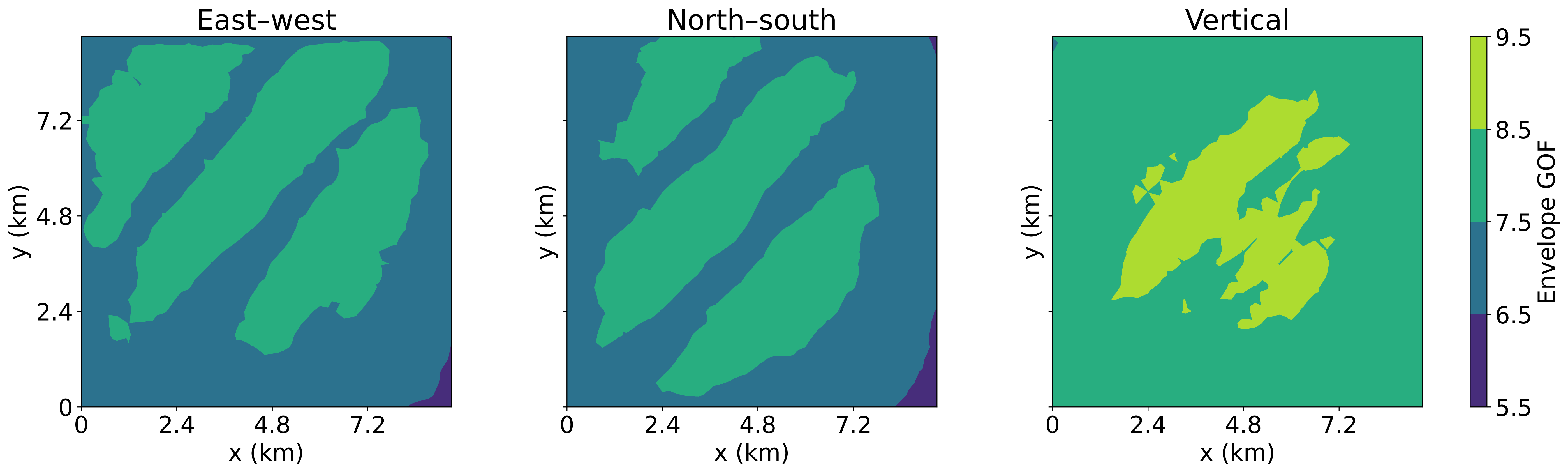}
        \caption{}
        \label{fig:EG_nume}
    \end{subfigure}
    \hfill
    \begin{subfigure}[t]{0.8\textwidth}
        \centering
        \includegraphics[width=\textwidth]{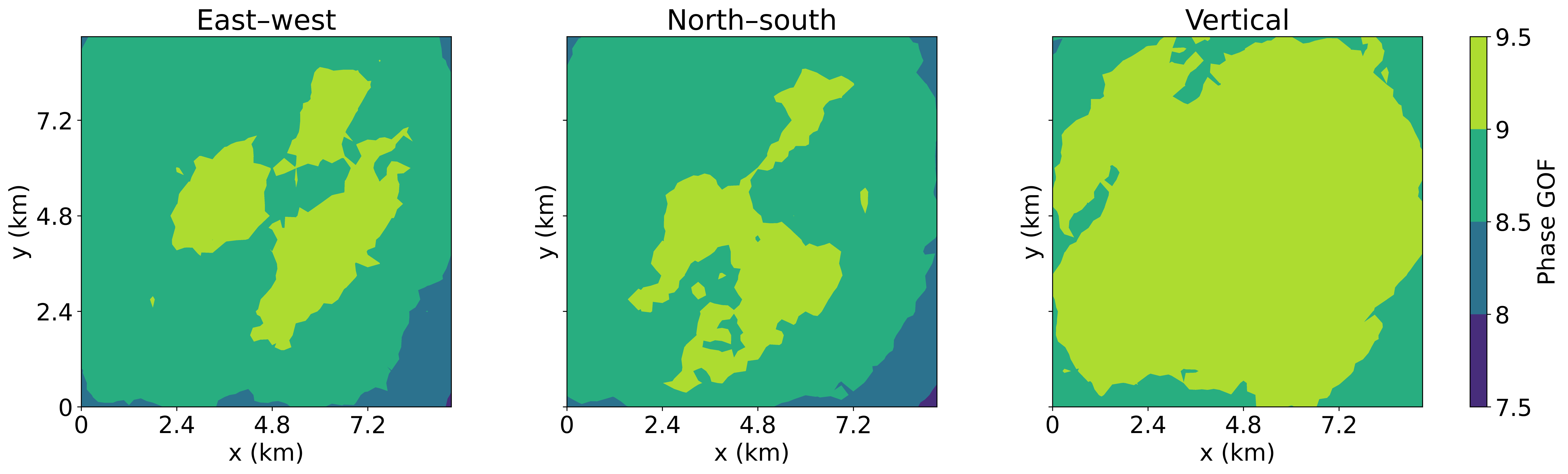}
        \caption{}
        \label{fig:PG_nume}
    \end{subfigure}
    \caption{Component-wise envelope (a) and phase (b) GOF maps at the free surface for the fine-tuned MIFNO (800 KKNPP samples).}
    \label{fig:gof_ft}
\end{figure}

Figure~\ref{fig:gof_ft} maps the mean envelope and phase GOF of the fine-tuned model at each free-surface station, separately for the three components and averaged over the 100 test samples. Phase agreement is excellent across the domain. Station-wise means are $\mathrm{PG}=8.84$ and $8.83$ on the horizontal components, with more than $90\%$ of stations above $8.5$, and $\mathrm{PG}=9.13$ on the vertical component, where about three quarters of the stations exceed $9$. The lower phase scores sit at the edges and remain above about $7.8$. 

Envelope agreement depends on the component. On the vertical component the mean is $\mathrm{EG}=8.28$, and $89\%$ of stations lie above $8$. On the horizontal components the mean is $\mathrm{EG}=7.40$: the surface stays in the good range, the higher scores approach $8$ along three parallel bands, and values near $6$ occur only in the corners. The sample-wise scores in Fig.~\ref{fig:gof_hist} therefore combine a uniformly excellent phase with an envelope that is excellent on the vertical component and good on the horizontal components, over the whole free surface.

\begin{table}
  \centering
  \caption{Mean $\pm$ standard deviation of metrics on 100 test samples.}
  \label{tab:metrics}
  \small
  \begin{tabular}{lccccccc}
    \toprule
    Model & rMAE & rRMSE & rFFT$_\mathrm{low}$ & rFFT$_\mathrm{mid}$ & rFFT$_\mathrm{high}$ & EG & PG \\
    \midrule
    Pretrained    & $0.33{\pm}0.04$ & $0.54{\pm}0.10$ & $-0.52{\pm}0.17$ & $-0.60{\pm}0.12$ & $-0.67{\pm}0.12$ & $6.19{\pm}0.31$ & $6.24{\pm}0.21$
    \\
    From scratch  & $0.22{\pm}0.03$ & $0.31{\pm}0.03$ & $-0.68{\pm}0.05$ & $-0.94{\pm}0.01$ & $-0.97{\pm}0.01$ & $5.81{\pm}0.22$ & $6.75{\pm}0.27$
    \\
    Fine-tuned    & $0.19{\pm}0.03$ & $0.27{\pm}0.04$ & $-0.29{\pm}0.08$ & $-0.30{\pm}0.09$ & $-0.30{\pm}0.11$ & $7.68{\pm}0.38$ & $8.93{\pm}0.24$  \\
    \bottomrule
  \end{tabular}
  
  \vspace{0.6em}
  \begin{minipage}{\linewidth}
    \footnotesize
    rMAE: relative MAE; rRMSE: relative RMSE; rFFT: relative frequency bias in 0--1\,Hz (low), 1--2\,Hz (mid), 2--5\,Hz (high); EG: envelope GOF; PG: phase GOF. Fine-tuning on 800 KKNPP samples lowers the relative errors and reduces the negative spectral bias in every band. A negative rFFT bias near $-0.30$ remains from 0 to 5\,Hz. The model trained from scratch on the same 800 samples stays below the fine-tuned scores, with a high-frequency bias close to $-1$.
  \end{minipage}
\end{table}

Training the same architecture from scratch on these 800 KKNPP samples leaves the envelope below the pretrained score ($\mathrm{EG}=5.81$) and the phase only slightly above it ($\mathrm{PG}=6.75$), while the mid- and high-frequency bias falls to about $-0.94$ in the mid band and $-0.97$ in the high band (Table~\ref{tab:metrics}). Fine-tuning from the HEMEW$^S$-3D weights is what raises the same test set to $\mathrm{EG}=7.68$ and $\mathrm{PG}=8.93$, so the transferred representation is required for the site-specific calibration to succeed.

\subsection{Chained fine-tuning}

Two protocols are compared on the same KKNPP test set. Both are scored as the number of training simulations drawn from the full folded database increases from 50 to 800. That database combines the three geological models Z, R and ZR, with the LBO deformations and the intra-layer heterogeneities of Section~\ref{sec:geology}. Direct fine-tuning starts from the HEMEW$^S$-3D checkpoint and uses only this set. Chained fine-tuning starts from the model already fine-tuned on 800 simulations of geology Z \citep{bakhkhakh:hal-05713609}, and then continues on the full folded set. Because that simpler database and its training already exist, the additional cost is limited to generating and training on the new folded simulations.

\begin{figure}
  \centering
  \includegraphics[width=0.92\linewidth]{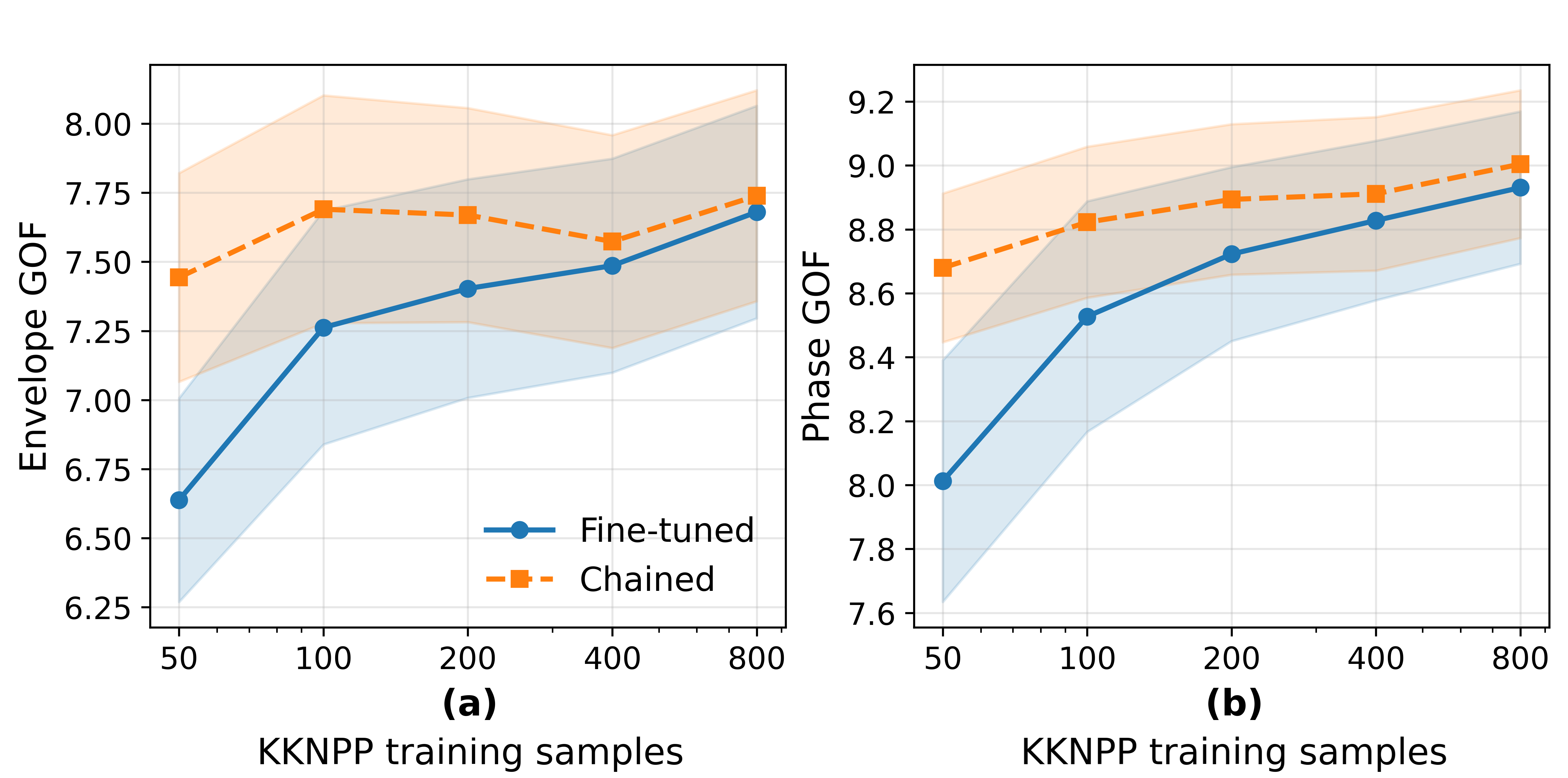}
  \caption{Mean envelope (a) and phase (b) GOF on the KKNPP test set versus the number of site-specific training simulations. Shaded bands are the standard deviation across the 100 test samples. Fine-tuned starts from HEMEW$^S$-3D; chained starts from the Z-adapted model.}
  \label{fig:gof_ntrain}
\end{figure}

Figure~\ref{fig:gof_ntrain} shows that this saving matters most while the folded set is small. With 50 simulations of that set, the chained model reaches $\mathrm{EG}=7.44$ and $\mathrm{PG}=8.68$, compared with $6.64$ and $8.01$ for direct fine-tuning. With 100 simulations, the chained envelope ($7.69$) already matches the envelope that direct fine-tuning reaches only at 800 simulations ($7.68$), and the chained phase ($8.82$) matches direct fine-tuning near 400 simulations ($8.83$). At 800 simulations the two curves meet ($\mathrm{EG}=7.74$ compared with $7.68$, $\mathrm{PG}=9.00$ compared with $8.93$). About 100 new simulations of the full database are therefore enough to recover the envelope level that direct fine-tuning reaches only with 800, without repeating the 800 simulations of geology Z. Once the folded set is already this large, the earlier stage adds little.

\subsection{Applications for nuclear seismic hazard analysis}
\label{sec:Implications}

Within the band resolved by the mesh, the fine-tuned surrogate follows the SEM3D free-surface wavefield closely enough for regional screening. At ${\sim}0.037$\,s per inference, these evaluations supply large ensembles for uncertainty propagation in nuclear site-response studies \citep{alvesfernandes2024wcee,lehmann2023neurips}. Such ensembles can feed the source-to-structure workflow of \citet{korres2021}, \citet{korres2023jee}, and \citet{gatti2018sdee}, ahead of soil--structure interaction and equipment response.

Seismic hazard assessment still requires two extensions of this setup.
\citet{gatti2018sdee} and \citet{castroCruz2021} compared synthetic time histories with recordings of the 2007 Chuetsu-Oki aftershocks at the KKNPP site. The fine-tuned MIFNO cannot yet be evaluated in the same way, because the hypocentres of these aftershocks, as located by the Japan Meteorological Agency \citep{JMA2007}, lie outside the present
domain. The comparison therefore first requires a larger domain and a wider range of source positions. A larger earthquake further requires an extended rupture. A point source with a single rise time cannot produce the velocity pulse of a large event or the amplification caused by forward directivity, and the domain must also contain the whole
fault. Both extensions enlarge the geological input that the surrogate must take.

\section{Conclusion}
\label{sec:conclusion}
This study applied a transfer-learned Multiple-Input Fourier Neural Operator to site-specific seismic ground-motion prediction at the Kashiwazaki--Kariwa Nuclear Power Plant. A dedicated database of 1000 SEM3D simulations, incorporating folded geology and uncertain layer velocities, was used to fine-tune a model pretrained on the HEMEW$^S$-3D database of horizontally layered media.

The results of this work emphasise that site-specific fine-tuning is needed to keep the number of new high-fidelity simulations small. This is consistent with the transfer-learning results obtained at Le~Teil with a few hundred site simulations \citep{lehmann2023neurips,lehmann2024ejece}, and with the transfer of a pretrained neural operator to a shifted target problem \citep{goswami2022tl}. The operator pretrained on HEMEW$^S$-3D does not place the $P$- and $S$-wave arrivals of the folded KKNPP geology. Fine-tuning on the site-specific set restores arrival times and waveform envelopes. Training the same architecture from scratch on these 800 samples stays well behind. This is expected, because learning the operator without the pretrained weights requires a much larger dataset than the one assembled here. Chained fine-tuning reduces the cost further because its first stage uses a simpler database that has already been generated and used for training \citep{bakhkhakh:hal-05713609}: 800 simulations of the single reference geology Z, with fixed interfaces. Starting from those weights, about 100 new simulations of the folded KKNPP database reach the envelope level that direct fine-tuning reaches only with 800 folded simulations. The saving is the generation and the training of the remaining folded samples. Once the folded set is already large, the two workflows converge. The comparison with a Japan-specific GMPE remains a check on the PGA level. Agreement of the SEM3D and MIFNO peak accelerations with the empirical trend supports amplitude realism, and waveform agreement is still judged against the physics-based reference.

Overall, these findings open a practical path toward uncertainty quantification and ensemble-based seismic hazard analyses at nuclear sites, in which transfer-learned neural operators help bridge high-fidelity 3D wave propagation and the large scenario counts required for probabilistic assessment \citep{lehmann2023neurips}. Future work will address the remaining spectral amplitude deficit, extended fault sources, validation against the 2007 plant recordings, coupling to soil--structure interaction models and uncertainty quantification ensembles at KKNPP.


\begin{acknowledgments}
This work was supported by the Association Nationale de la Recherche et de la Technologie (ANRT) under CIFRE agreement No.~2024/1285, and in part by the SIGMA-3 project funded by EDF. Part of the research was carried out at the Laboratoire de M\'ecanique Paris-Saclay (LMPS), Universit\'e Paris-Saclay. The simulations and network training were performed using HPC resources of the M\'esocentre of Universit\'e Paris-Saclay (Ruche cluster). We thank F.~Lehmann for providing the pretrained MIFNO weights.

All authors contributed to the conception and design of the study. M.~Bakhkhakh performed the numerical simulations and the analysis and wrote the first draft of the manuscript. All authors commented on previous versions of the manuscript and read and approved the final version.

The authors declare no conflict of interest.
\end{acknowledgments}

\begin{dataavailability}
The simulation database and the fine-tuned models were produced under an industrial research contract (CIFRE agreement) with EDF; they are therefore not publicly available at the time of submission. They can be made available to the editor and reviewers, and to other researchers for research purposes, on request to the corresponding author. The SEM3D code, the pretrained multiple-input Fourier neural operator and its training database (HEMEW$^S$-3D) are openly available.
\end{dataavailability}

\bibliographystyle{gji}
\bibliography{references_kknpp_GJI}

\label{lastpage}
\end{document}